\documentclass[aps,prd,reprint,floatfix,superscriptaddress,nofootinbib]{revtex4-2}
\usepackage{amsmath,amssymb,mathrsfs}
\usepackage{graphicx}
\usepackage{placeins}
\usepackage[hidelinks]{hyperref}
\usepackage{xcolor}

\newcommand{\dd}{\mathrm{d}}
\newcommand{\ii}{\mathrm{i}}
\newcommand{\Id}{\mathsf{I}}
\newcommand{\Ps}{\boldsymbol{\Psi}}
\newcommand{\cF}{\mathscr{F}}
\newcommand{\cU}{\mathcal{U}}

\begin{document}

\title{Polar quasinormal modes and quasibound states of black holes in
quadratic gravity}

\author{Qi Lai}
\email{laiqi23@mails.ucas.ac.cn}
\affiliation{International Centre for Theoretical Physics Asia-Pacific, University of Chinese Academy of Sciences, 100190 Beijing, China}
\affiliation{School of Physical Sciences, University of Chinese Academy of Sciences, Beijing 100049, China}

\author{Yun-Song Piao}
\email{yspiao@ucas.ac.cn}
\affiliation{School of Physical Sciences, University of Chinese Academy of Sciences, Beijing 100049, China}
\affiliation{International Centre for Theoretical Physics Asia-Pacific, University of Chinese Academy of Sciences, Beijing 100190, China}
\affiliation{School of Fundamental Physics and Mathematical Sciences, Hangzhou Institute for Advanced Study, University of Chinese Academy of Sciences, Hangzhou 310024, China}
\affiliation{Institute of Theoretical Physics, Chinese Academy of Sciences, Beijing 100190, China}

\author{Jun Zhang}
\email{zhangjun@ucas.ac.cn}
\affiliation{International Centre for Theoretical Physics Asia-Pacific, University of Chinese Academy of Sciences, 100190 Beijing, China}
\affiliation{Taiji Laboratory for Gravitational Wave Universe (Beijing/Hangzhou), University of Chinese Academy of Sciences, 100049 Beijing, China}

\begin{abstract}
We derive coupled second-order master equations for polar spin-2
perturbations of Schwarzschild and non-Schwarzschild black holes
in quadratic gravity and compute their quasinormal modes (QNMs)
and quasibound states (QBSs) for $\ell=1$ and $\ell=2$.
On the non-Schwarzschild branch, the Tensor and massless-led
QNMs exhibit an avoided crossing near the bifurcation.
On this branch, the ADM mass and the complex frequencies of
both QNMs and QBSs approach finite, nonzero values as the
horizon radius tends to zero at fixed spin-2 mass.
Although the six fundamental QNM families considered remain
damped for $0.005\leq p\lesssim1.127$, where $p=\mu r_h$
is the dimensionless horizon radius, we find growing
quadrupolar QBSs on both sides of the bifurcation.
In particular, we find a quadrupolar instability for $p>p_c$,
where non-Schwarzschild black holes are stable against
monopole perturbations.
\end{abstract}

\maketitle
\raggedbottom

\section{Introduction}
\label{sec:introduction}
Observations of gravitational waves (GWs) from merging black holes provide a probe to
gravity in the strong-field, dynamical regime~\cite{LIGOScientific:2016aoc}.
According to black hole perturbation theory, ringdown GWs contain a superposition of quasinormal modes (QNMs) of the remnant black hole.
In general relativity (GR), frequencies of the QNMs of a Kerr black hole are determined by its mass and spin.
Measurements of multiple ringdown modes can therefore test whether their frequencies and damping times are consistent with a single Kerr spectrum~\cite{Ghosh:2021mrv,Baibhav:2023clw,LIGOScientific:2021sio,LIGOScientific:2025wao}.
Third-generation ground-based detectors and space-based interferometers are expected to improve the prospects for resolving subdominant ringdown modes and testing for deviations from the Kerr spectrum~\cite{ET:2019dnz,LISA:2022kgy}.
These prospects motivate the calculation of black-hole QNM spectra in theories beyond GR.

Quadratic curvature terms are generally expected in extensions of GR.
When treating as higher dimension operators in the gravitational effective field theory, the quadratic terms do not contribute in four-dimensional vacuum gravity~\cite{deRham:2020ejn,deRham:2021bll}.
However, when treating as operators in a full higher-derivative theory, they can result in presence of new degrees of freedom.
In particular, quadratic gravity extends the Einstein-Hilbert action by terms quadratic in the Weyl tensor and the Ricci scalar and is renormalizable~\cite{Stelle:1976gc}.
Beside the massless spin-2 degree of freedom as in GR, this full higher-derivative theory also propagates a massive spin-2 ghost of mass $\mu$ and a massive scalar of mass $m_0$~\cite{Stelle:1977ry,Hindawi:1995an}.
These additional degrees of freedom can give rise to nonperturbative black-hole solutions. It is knowns that quadratic gravity admits two known branches of regular, static, spherically symmetric, asymptotically flat black holes: the Ricci-flat Schwarzschild solution and the non-Schwarzschild solutions with a nonzero Ricci tensor~\cite{Lu:2015cqa,Lu:2015psa}.\footnote{Interestingly, a dynamical transition between black-hole branches can also modify the binary coalescence waveform~\cite{Held:2025ckb}.} 

Let $\mu$ be the mass of the massive spin-2 degree of freedom and use the dimensionless
parameter $p=\mu r_h$ to label solutions along each branch, where
$r_h$ is the horizon radius, the two branches meet at the bifurcation point $p_c\simeq0.876$, below which Schwarzschild black holes are unstable
against monopole perturbations~\cite{Babichev:2013una,Brito:2013wya}.
Non-Schwarzschild black holes share this instability below the bifurcation
and are stable against monopole perturbations for $p>p_c$~\cite{Held:2022abx,Konoplya:2025afm}.
The two branches also differ in their static quadrupolar tidal
response~\cite{Bhattacharyya:2026xmy}. The non-Schwarzschild geometry shifts the QNM frequencies of test
fields~\cite{Cai:2015fia,Zinhailo:2018ska,Zinhailo:2019rwd}, with higher overtones particularly sensitive
to the Weyl term~\cite{Konoplya:2022iyn}.
In the axial sector, both branches support a massless-led QNM family and additional families
associated with the massive spin-2 field~\cite{Antoniou:2024jku}.

In this work, we investigate the polar perturbations on the two branches of black hole solutions. As we will show in this paper, the independent spin-0 perturbation can be separated, leaving massless and massive spin-2 channels for $\ell\ge2$. These channels decouple on Schwarzschild but are coupled by the nonzero background Ricci tensor on the non-Schwarzschild branch, motivating a separate analysis of the polar spectrum. The massive spin-2 field also supports quasibound states (QBSs), resonances with exponentially decaying massive components at infinity. On Schwarzschild, horizon absorption gives quasibound states of both massive spin-2 and vector fields a finite lifetime~\cite{Brito:2013wya,Rosa:2011my}. For small $M\mu$, ordinary QBSs follow a hydrogenic spectrum, with fractional binding $\propto(M\mu)^2$ and a decay rate suppressed by a high power of $M\mu$~\cite{Brito:2020lup}. The massive spin-2 spectrum also contains a special dipole with finite fractional binding in the small-mass limit~\cite{Brito:2013wya,OuldElHadj:2024psw}. On the non-Schwarzschild branch, the modified geometry changes both binding properties and decay or growth rates, and the $\ell\ge2$ states acquire an outgoing massless component through channel mixing.

We also compute the polar spin-2 QNMs and QBSs of Schwarzschild and non-Schwarzschild black holes in quadratic gravity. We reduce the perturbation equations to a system of coupled second-order master equations, classify the mode families for $\ell=1$ and $\ell\ge2$, and obtain their spectra on both branches. On Schwarzschild, each massive QNM family approaches the spectrum of a massless field as $p\to0$, and we follow the families through the complex plane. On the non-Schwarzschild branch, we determine the shifts of the real frequencies and damping rates, the changes in frequency separations and damping-rate ordering, and the role of the massless channel. For the QBSs, we identify the hydrogenic quadrupole branches, follow the special dipole, and determine how their binding and lifetime change on the non-Schwarzschild branch.

The paper is organized as follows. Section~\ref{sec:theory} introduces quadratic gravity and the two black-hole branches.
Section~\ref{sec:polar} derives the polar master system and the boundary conditions of the two spectral problems.
Sections~\ref{sec:qnm} and~\ref{sec:qbs} present the QNM and QBS spectra, and Sec.~\ref{sec:discussion} discusses the results.
Throughout this paper, we use units with $G=\hbar=c=1$.

\section{Quadratic gravity and black-hole perturbations}
\label{sec:theory}

In terms of the Jordan-frame metric $g^J_{\mu\nu}$, the action of
vacuum quadratic gravity in four dimensions can be written as~\cite{Stelle:1976gc,Stelle:1977ry}
\begin{equation}
 S_J=\frac{1}{2}\int \dd^4x\,\sqrt{-g_J}
 \left(R_J-\alpha C^J_{\mu\nu\rho\sigma}C_J^{\mu\nu\rho\sigma}
             +\beta R_J^2\right),
 \label{eq:action}
\end{equation}
where $C^J_{\mu\nu\rho\sigma}$ is the Weyl tensor. The positive couplings $\alpha$ and $\beta$ set the masses of the
additional spin-2 and spin-0 fields,
\begin{equation}
 \mu^2=\frac{1}{2\alpha},\qquad m_0^2=\frac{1}{6\beta}.
 \label{eq:masses}
\end{equation}
Using the four-dimensional Gauss--Bonnet identity, we rewrite the
Weyl-squared term in terms of the Ricci tensor and Ricci scalar, up to a
topological term. Metric variation then gives the fourth-order field
equations
\begin{align}
 0={}&G^J_{\mu\nu}
 -2\left(\beta-\frac{\alpha}{3}\right)
 (\nabla^J_\mu\nabla^J_\nu-g^J_{\mu\nu}\Box_J)R_J
 \nonumber\\
 &-2\alpha\Box_J G^J_{\mu\nu}
 -4\alpha\left(R^J_{\mu\rho\nu\sigma}
       -\frac14g^J_{\mu\nu}R^J_{\rho\sigma}\right)R_J^{\rho\sigma}
 \nonumber\\
 &+2\left(\beta+\frac{2\alpha}{3}\right)
       \left(R^J_{\mu\nu}-\frac14g^J_{\mu\nu}R_J\right)R_J.
 \label{eq:full-field-equations}
\end{align}
Taking the trace of Eq.~\eqref{eq:full-field-equations}
gives
\begin{equation}
 6\beta\Box_J R_J-R_J=0.
 \label{eq:trace-equation}
\end{equation}

\subsection{Auxiliary-field formulation}
\label{sec:spin-2-sector}

To reduce the differential order, we first introduce a scalar $\psi$ by
replacing $R_J+\beta R_J^2$ in the Jordan-frame action with
$e^\psi R_J-(e^\psi-1)^2/(4\beta)$.
Varying $\psi$ at fixed $g^J_{\mu\nu}$ gives
$e^\psi=1+2\beta R_J$. Eliminating $\psi$ therefore recovers Eq.~\eqref{eq:action}
for $1+2\beta R_J>0$.
We define the Einstein-frame metric by
\begin{equation}
 g_{\mu\nu}=e^\psi g^J_{\mu\nu}.
 \label{eq:frame-relation}
\end{equation}
The Weyl-squared action is conformally invariant in four dimensions.
Introducing a symmetric auxiliary tensor $f_{\mu\nu}$ for this term~\cite{Hindawi:1995an,Held:2022abx,Hinterbichler:2015soa}
and omitting total derivatives, we obtain
\begin{align}
 S_{\rm aux}=\int\dd^4x\sqrt{-g}\,\bigg[
 &\frac12R-\frac34(\nabla\psi)^2\nonumber\\
 &-\frac34m_0^2(1-e^{-\psi})^2+f_{\mu\nu}G^{\mu\nu}\nonumber\\
 &+\frac{\mu^2}{2}(f_{\rho\sigma}f^{\rho\sigma}-f^2)\bigg],
 \label{eq:auxiliary-action}
\end{align}
where $f=g^{\mu\nu}f_{\mu\nu}$. Varying this action with respect to
$f_{\mu\nu}$, $\psi$, and $g^{\mu\nu}$ yields the coupled
second-order equations, which we write as
\begin{align}
 0={}&G_{\mu\nu}+\mu^2(f_{\mu\nu}-fg_{\mu\nu}),
 \label{eq:auxiliary-metric}\\
 0={}&\Box\psi-m_0^2 e^{-\psi}(1-e^{-\psi}),
 \label{eq:auxiliary-scalar-eom}\\
 0={}&\cF_{\mu\nu}\equiv\Box f_{\mu\nu}-\nabla_\mu\nabla_\nu f
       +2R_{\mu\rho\nu\sigma}f^{\rho\sigma}\nonumber\\
 &+\mu^2\left[f_{\mu\nu}(f-1)
       +g_{\mu\nu}\left(f+\frac12 f_{\rho\sigma}f^{\rho\sigma}\right)\right]
       -T^\psi_{\mu\nu},
 \label{eq:auxiliary-tensor-eom}
\end{align}
where the scalar stress tensor is
\begin{equation}
 T^\psi_{\mu\nu}
 =\frac32\nabla_\mu\psi\nabla_\nu\psi
 -\frac34g_{\mu\nu}\left[(\nabla\psi)^2
                         +m_0^2(1-e^{-\psi})^2\right].
 \label{eq:auxiliary-scalar-stress}
\end{equation}
Equation~\eqref{eq:auxiliary-metric} relates the auxiliary tensor to
the curvature,
\begin{equation}
 f_{\mu\nu}=-\frac1{\mu^2}
       \left(R_{\mu\nu}-\frac16Rg_{\mu\nu}\right),
 \qquad R=-3\mu^2 f.
 \label{eq:auxiliary-curvature}
\end{equation}
Eliminating $f_{\mu\nu}$ from the action recovers the Weyl-squared
term in the Einstein frame.

The contracted Bianchi identity fixes the divergence of $f_{\mu\nu}$
through Eq.~\eqref{eq:auxiliary-metric}. Taking the trace of
Eq.~\eqref{eq:auxiliary-tensor-eom} and using
Eq.~\eqref{eq:auxiliary-curvature} gives $3\mu^2 f=T^{\psi\,\mu}{}_{\mu}$.
The two constraints are
\begin{align}
 \nabla^\nu f_{\mu\nu}&=\nabla_\mu f,\nonumber\\
f&=-\frac{(\nabla\psi)^2}{2\mu^2}
       -\frac{m_0^2}{\mu^2}(1-e^{-\psi})^2.
 \label{eq:auxiliary-constraints}
\end{align}

\subsection{Black-hole solutions}
\label{sec:black-hole-solution}

We consider regular, static, spherically symmetric, asymptotically
flat black-hole backgrounds, and use an overbar denotes evaluation on the background. 
With Eq.~\eqref{eq:trace-equation}, all regular, static, spherically symmetric, asymptotically
flat black-hole solutions in quadratic gravity are shown to be Ricci-scalar flat, i.e., $\bar{R}_J=0$~\cite{Nelson:2010ig, Lu:2015cqa}.
The scalar-field definition then gives $\bar\psi=0$, so the two metrics in Eq.~\eqref{eq:frame-relation} coincide. We denote their common value by $\bar g_{\mu\nu}$. The auxiliary-field relations further give $\bar R=\bar f=0$ and $\bar f_{\mu\nu}=-\bar R_{\mu\nu}/\mu^2$. 

We write the background metric as
\begin{equation}
 \dd\bar s^2=-A(r)\dd t^2+\frac{\dd r^2}{B(r)}
                  +r^2\dd\Omega_2^2,
 \label{eq:background}
\end{equation}
and normalize the time coordinate by $A(\infty)=1$. When approaching to the horizon $r=r_h$, both metric functions vanish linearly,
\begin{equation}
 A\simeq a_1(r-r_h),\qquad B\simeq b_1(r-r_h),
 \label{eq:background-horizon}
\end{equation}
and the surface gravity is $\kappa_{H}=\sqrt{a_1b_1}/2$. For given $r_h$
and $\mu$, the horizon series is fixed by the slope $b_1$. Equation~\eqref{eq:full-field-equations} admits two branches of such
black holes. Specifically, setting $b_1=1/r_h$ leads to the Schwarzschild solution, i.e., $A=B=F\equiv 1- 2M/r$. One can also construct a non-Schwarzschild solution by integrating outward from the horizon and tuning $b_1$ until the exponentially growing component is absent at large radius.
At large radius, the non-Schwarzschild solution has
\begin{equation}
 A=1-\frac{2M}{r}+O(e^{-\mu r}),\qquad
 B=1-\frac{2M}{r}+O(e^{-\mu r}),
 \label{eq:background-infinity}
\end{equation}
where $M$ is the ADM mass. The exponentially decaying Yukawa tails
are sourced by the massive spin-2 field~\cite{Stelle:1977ry,Lu:2015psa}. Different from the Schwarzschild solution that is also Ricci-flat, the non-Schwarzschild solution generally has non-trival $\bar R_{\mu\nu}$ and hence $\bar f_{\mu\nu}$. It is useful to compute the background value
\begin{equation}
 \begin{aligned}
\bar f_{\mu\nu} = -\operatorname{diag}\bigl(-A\rho_t,B^{-1}\rho_r,
 r^2\rho_o,r^2\sin^2\theta\,\rho_o\bigr)/ \mu^2.
 \end{aligned}
\end{equation}
with
\begin{equation}
 \begin{gathered}
 \rho_t=\frac{rB'+B-1}{r^2},\qquad
 \rho_r=\frac{rBA'/A+B-1}{r^2},\\
 \rho_o=-\frac{\rho_t+\rho_r}{2},
 \end{gathered}
 \label{eq:background-ricci-components}
\end{equation}
where primes denote derivatives with respect to $r$.

\begin{figure}[!tbp]
 \centering
 \includegraphics[width=\columnwidth,trim=7bp 12bp 7bp 20bp,clip]{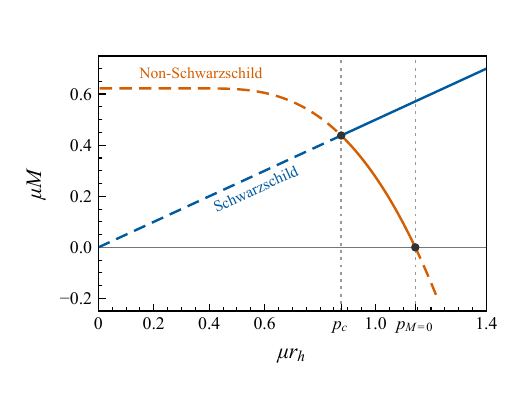}
 \caption{ADM mass $\mu M$ as a function of $p=\mu r_h$ on the
  Schwarzschild and non-Schwarzschild branches. The branches meet at
  $p_c$, and the non-Schwarzschild mass vanishes at $p_{M=0}$. Dashed
  segments mark the region $p<p_c$, where both branches are unstable
  against monopole perturbations, and the negative-mass part of the
  non-Schwarzschild branch.}
 \label{fig:branches}
\end{figure}

We parameterize both branches by the dimensionless horizon radius
\begin{equation}
 p=\mu r_h=\frac{r_h}{\sqrt{2\alpha}}.
 \label{eq:p}
\end{equation}
The parameter $p$ compares the horizon radius with the Compton
wavelength of the massive field. On Schwarzschild, $p\ll1$ gives the
small-mass limit, whereas $p\gg1$ separates the massive scale from
frequencies of order $r_h^{-1}$ and yields the low-energy GR limit.
The non-Schwarzschild branch is a nonperturbative family with a
different mass--radius relation~\cite{Kokkotas:2017zwt,Held:2022abx}.
Figure~\ref{fig:branches} shows the ADM mass along each branch.
The branches meet at the bifurcation point
$p_c\simeq0.876$~\cite{Held:2022abx,Antoniou:2024jku}. On the
Schwarzschild branch, $\mu M=p/2$. On the non-Schwarzschild branch, the
mass decreases with $p$ and vanishes at $p_{M=0}\simeq1.143$. Both
branches are unstable against monopole perturbations for
$p\lesssim p_c$~\cite{Held:2022abx}.

\subsection{Covariant perturbation equations}
\label{sec:covariant-perturbations}

We expand the fields to first order about either black-hole background,
\begin{equation}
 \begin{aligned}
  g_{\mu\nu}&=\bar g_{\mu\nu}+h_{\mu\nu},\\
  f_{\mu\nu}&=\bar f_{\mu\nu}+\delta f_{\mu\nu},\\
  \psi&=\delta\psi.
 \end{aligned}
 \label{eq:field-perturbations}
\end{equation}
Perturbation indices are raised and lowered with the background
metric $\bar g_{\mu\nu}$. The scalar equation~\eqref{eq:auxiliary-scalar-eom} linearizes to
\begin{equation}
 (\bar\Box-m_0^2)\delta\psi=0.
 \label{eq:scalar}
\end{equation}
For $\bar\psi=0$, Eqs.~\eqref{eq:auxiliary-scalar-stress}
and~\eqref{eq:auxiliary-constraints} imply
$\delta T^\psi_{\mu\nu}=0$ and $\delta f=0$.
The scalar perturbation therefore decouples at linear order,
and Eq.~\eqref{eq:auxiliary-curvature} gives $\delta R[h]=0$.
The equations for the spin-2 perturbations $h_{\mu\nu}$ and
$\delta f_{\mu\nu}$ then coincide with those of linearized
Einstein--Weyl gravity ($\beta=0$).

The linearized metric equation~\eqref{eq:auxiliary-metric} gives
\begin{equation}
 \delta R_{\mu\nu}[h]+\mu^2\delta f_{\mu\nu}=0,
 \label{eq:linear-metric}
\end{equation}
where $\delta R_{\mu\nu}[h]$ is the Ricci tensor perturbation induced
by $h_{\mu\nu}$. Linearizing the auxiliary tensor equation
\eqref{eq:auxiliary-tensor-eom} gives
\begin{align}
 0=\delta\cF_{\mu\nu}={}&
 (\bar\Box-\mu^2)\delta f_{\mu\nu}+(\delta\Box)\bar f_{\mu\nu}
 \nonumber\\
 &+2\delta R_{\mu\rho\nu\sigma}\bar f^{\rho\sigma}
 +2\bar R_{\mu\rho\nu\sigma}\delta(f^{\rho\sigma})
 \nonumber\\
 &+\frac{\mu^2}{2}h_{\mu\nu}\bar f_{\rho\sigma}\bar f^{\rho\sigma}
 +\frac{\mu^2}{2}\bar g_{\mu\nu}\delta(f_{\rho\sigma}f^{\rho\sigma}).
 \label{eq:linear-tensor}
\end{align}
Appendix~\ref{app:covariant-linearization} gives the variation of
the wave operator acting on $\bar f_{\mu\nu}$ and the inverse-metric
terms in $\delta(f^{\rho\sigma})$ and $\delta(f_{\rho\sigma}f^{\rho\sigma})$.

Linearizing the trace and divergence constraints
\eqref{eq:auxiliary-constraints} gives
\begin{align}
 0={}&\bar g^{\mu\nu}\delta f_{\mu\nu}-h^{\mu\nu}\bar f_{\mu\nu},
 \label{eq:trace-constraint}\\
 0={}&\bar\nabla^\mu\delta f_{\mu\nu}
 -h^{\mu\rho}\bar\nabla_\rho\bar f_{\mu\nu}
 \nonumber\\
 &-\bar g^{\mu\rho}\delta\Gamma^\lambda{}_{\rho\mu}\bar f_{\lambda\nu}
 -\bar g^{\mu\rho}\delta\Gamma^\lambda{}_{\rho\nu}\bar f_{\mu\lambda},
 \label{eq:bianchi-constraint}
\end{align}
where $\delta\Gamma^\lambda{}_{\mu\nu}$ is the connection perturbation.
On the non-Schwarzschild branch, $\bar f_{\mu\nu}\ne0$, so the metric
perturbation enters both the auxiliary tensor equation and its
constraints. Together with Eq.~\eqref{eq:linear-metric}, these
equations form a coupled second-order system.

\section{Polar perturbations}
\label{sec:polar}

\subsection{Harmonic decomposition and gauge fixing}
\label{sec:harmonics-constraints}

We decompose the metric perturbation $h_{\mu\nu}$ and the
auxiliary-field perturbation $\delta f_{\mu\nu}$ into polar
spherical harmonics with time dependence $e^{-\ii\omega t}$.
On the unit two-sphere with metric $\gamma_{AB}$ and covariant
derivative $D_A$, we use angular indices $A,B\in\{\theta,\phi\}$.
Following Ref.~\cite{Martel:2005ir}, we construct the even-parity vector and trace-free tensor
harmonics from the scalar spherical harmonics $Y_{\ell m}$ as
\begin{equation}
 Y=Y_{\ell m},\quad Y_A=D_AY,\quad
 Y_{AB}=D_AD_BY+\frac{\Lambda}{2}\gamma_{AB}Y,
 \label{eq:harmonics}
\end{equation}
where $\Lambda=\ell(\ell+1)$. We also define $\lambda=(\Lambda-2)/2=(\ell-1)(\ell+2)/2$. The harmonic identities used below are
\begin{equation}
 D^AY_A=-\Lambda Y,\qquad D^BY_{AB}=-\lambda Y_A.
\end{equation}
By spherical symmetry, the radial
equations are independent of $m$, so it suffices to consider
$m=0$. In this case, $Y_\phi=Y_{\theta\phi}=0$ and
$Y_{\phi\phi}=-\sin^2\theta\,Y_{\theta\theta}$.
\begin{widetext}
In the coordinate basis $(t,r,\theta,\phi)$, the perturbations
take the form
\begin{equation}
 h_{\mu\nu}=e^{-\ii\omega t}
 \begin{pmatrix}
 AH_0Y&H_1Y&j_tY_\theta&0\\
 H_1Y&B^{-1}H_2Y&j_rY_\theta&0\\
 j_tY_\theta&j_rY_\theta&r^2(KY+\widetilde GY_{\theta\theta})&0\\
 0&0&0&r^2\sin^2\theta(KY-\widetilde GY_{\theta\theta})
 \end{pmatrix},
 \label{eq:metric-harmonics}
\end{equation}
\begin{equation}
 \delta f_{\mu\nu}=-\frac{e^{-\ii\omega t}}{\mu^2}
 \begin{pmatrix}
 AQ_0Y&Q_1Y&\eta_0Y_\theta&0\\
 Q_1Y&B^{-1}Q_2Y&\eta_1Y_\theta&0\\
 \eta_0Y_\theta&\eta_1Y_\theta&r^2(Q_LY+GY_{\theta\theta})&0\\
 0&0&0&r^2\sin^2\theta(Q_LY-GY_{\theta\theta})
 \end{pmatrix}.
 \label{eq:auxiliary-harmonics}
\end{equation}
\end{widetext}
All perturbation amplitudes depend only on $r$.

For convenience, we introduce the notation $\sigma=-\ii\omega$,
$u=A'/A$, and $v=B'/B$, where primes denote derivatives with
respect to $r$.
Diffeomorphism invariance allows us to fix the gauge through
an infinitesimal coordinate transformation
$x^\mu\mapsto x^\mu+\xi^\mu$.
Keeping the background fields fixed, the perturbations
transform at linear order as
\begin{align}
 h_{\mu\nu}&\mapsto h_{\mu\nu}
 -\mathcal L_\xi\bar g_{\mu\nu},\nonumber\\
 \delta f_{\mu\nu}&\mapsto\delta f_{\mu\nu}
 -\mathcal L_\xi\bar f_{\mu\nu}.
 \label{eq:gauge-transformation}
\end{align}
The polar gauge vector can be decomposed as
\begin{equation}
 \begin{aligned}
 \xi_t&=e^{\sigma t}p_t(r)Y,\\
 \xi_r&=e^{\sigma t}p_r(r)Y,\\
 \xi_A&=e^{\sigma t}r^2L(r)Y_A,
 \end{aligned}
 \label{eq:polar-gauge-vector}
\end{equation}
where $p_t$, $p_r$, and $L$ are arbitrary radial functions.
For $\ell\ge2$, the metric amplitudes $j_t$, $j_r$, and
$\widetilde G$ transform as
\begin{equation}
 \begin{aligned}
 j_t&\mapsto j_t-p_t-r^2\sigma L,\\
 j_r&\mapsto j_r-p_r-r^2L',\\
 \widetilde G&\mapsto\widetilde G-2L.
 \end{aligned}
 \label{eq:polar-gauge-transformation}
\end{equation}
Choosing $L=\widetilde G/2$, $p_t=j_t-r^2\sigma L$,
and $p_r=j_r-r^2L'$ completely fixes the polar gauge
freedom and yields the Regge--Wheeler gauge
$j_t=j_r=\widetilde G=0$~\cite{Regge:1957td}.
Since the auxiliary-field and metric perturbations transform
under the same gauge vector, no further gauge conditions
can be imposed on $\delta f_{\mu\nu}$.

For $\ell=1$, the trace-free tensor harmonic vanishes,
$Y_{AB}=0$, so $\widetilde G$ and $G$ are absent.
The first two relations in Eq.~\eqref{eq:polar-gauge-transformation}
still apply. The conditions $j_t=j_r=0$ therefore leave a
residual gauge transformation with
\begin{equation}
 p_t=-r^2\sigma L,\qquad p_r=-r^2L'.
 \label{eq:dipole-residual-gauge}
\end{equation}
Under this residual transformation, the metric amplitudes
$H_0$ and $K$ transform as
\begin{align}
 H_0&\mapsto H_0+\frac{2r^2\sigma^2}{A}L-r^2BuL',
 \nonumber\\
 K&\mapsto K+2L+2BrL'.
\end{align}
The terms proportional to $L'$ cancel in the combination
$\Upsilon=H_0+ruK/2$, giving
\begin{equation}
 \Upsilon\mapsto\Upsilon+\left(ru+\frac{2r^2\sigma^2}{A}\right)L.
 \label{eq:dipole-gauge-variation}
\end{equation}
Wherever $ru+2r^2\sigma^2/A\ne0$, we can therefore fix the
remaining gauge freedom by imposing
\begin{equation}
 \Upsilon=H_0+\frac{ru}{2}K=0.
 \label{eq:dipole-gauge}
\end{equation}

Substituting the harmonic decompositions
\eqref{eq:metric-harmonics} and~\eqref{eq:auxiliary-harmonics}
into Eqs.~\eqref{eq:linear-metric}--\eqref{eq:bianchi-constraint},
with the background coefficients~\eqref{eq:background-ricci-components}
and the covariant variations given in
Appendix~\ref{app:covariant-linearization}, we replace
$\partial_t$ by $\sigma$ and extract the coefficients of the
independent spherical harmonics. We impose the gauge conditions
specified above, except for Eq.~\eqref{eq:dipole-gauge}, which is
imposed during the subsequent radial reduction.
For the metric equation~\eqref{eq:linear-metric}, the $tt$, $tr$,
and $rr$ radial relations are obtained by removing the factors
$Ae^{\sigma t}Y$, $e^{\sigma t}Y$, and $B^{-1}e^{\sigma t}Y$,
respectively, and the $aA$ relations by removing $e^{\sigma t}Y_A$,
where $a,b\in\{t,r\}$. The angular trace and trace-free relations,
denoted by $(AB)_L$ and $(AB)_T$, follow from the combinations
$(\theta\theta)+\csc^2\theta\,(\phi\phi)$ and
$(\theta\theta)-\csc^2\theta\,(\phi\phi)$, respectively, after
removing the common factors $2r^2e^{\sigma t}Y$ and
$2r^2e^{\sigma t}Y_{\theta\theta}$. For the divergence constraint~\eqref{eq:bianchi-constraint},
we extract the coefficients of $e^{\sigma t}Y$ in the $t$ and $r$
components and of $e^{\sigma t}Y_A$ in the $A$ component.

For the auxiliary-field equation~\eqref{eq:linear-tensor},
the corresponding harmonic decomposition is
\begin{align}
 \delta\cF_{ab}&=-\frac{e^{\sigma t}}{\mu^2}
 Y\begin{pmatrix}
 A\mathcal A_{tt}&
 \mathcal A_{tr}\\
 \mathcal A_{tr}&
 B^{-1}\mathcal A_{rr}
 \end{pmatrix}_{ab},
 \nonumber\\
 \delta\cF_{aA}&=-\frac{e^{\sigma t}}{\mu^2}
 \mathcal A_{aA}Y_A,
 \nonumber\\
 \delta\cF_{AB}&=-\frac{e^{\sigma t}}{\mu^2}
 r^2(\mathcal A_L\gamma_{AB}Y
 +\mathcal A_TY_{AB}),
 \label{eq:auxiliary-component-projections}
\end{align}
where $\mathcal A_{ab}$,
$\mathcal A_{aA}$,
$\mathcal A_L$, and
$\mathcal A_T$
are the radial coefficients, which depend linearly on
the perturbation amplitudes and their radial derivatives
up to second order\footnote{Explicit expressions for the radial relations are
shown in Appendix~\ref{app:radial-components}.}.

\subsection{First-order radial systems}
\label{sec:radial-reduction}

We now reduce the radial component relations to a first-order
system for each multipole sector at nonzero frequency, on
radial intervals where the reduction is nonsingular.

\subsubsection{Multipoles of $\ell\ge2$}
The $(AB)_T$ component of the metric equation~\eqref{eq:linear-metric}
and the trace constraint~\eqref{eq:trace-constraint}
give, respectively,
\begin{align}
 H_2&=H_0-2r^2G,
 \label{eq:angular-reconstruction}\\
 Q_0&=Q_2+2Q_L+\rho_tH_0-\rho_rH_2-2\rho_oK,
 \label{eq:trace-reconstruction}
\end{align}
which allow us to eliminate $H_2$ and $Q_0$. To eliminate $H_0$ as well, we collect the remaining
eight amplitudes into the radial state
\begin{equation}
 \boldsymbol x=(H_1,K,Q_1,Q_2,\eta_0,\eta_1,Q_L,G)^T.
 \label{eq:radial-amplitudes}
\end{equation}

We first combine the $tt$, $rr$, and $(AB)_L$ radial
relations of Eq.~\eqref{eq:linear-metric}, normalized as in
Sec.~\ref{sec:harmonics-constraints}, with weights
$1/2$, $1/2$, and $-1$, respectively, to eliminate
$H_0''$, $K''$, $H_1'$, and $H_2'$.
Using Eq.~\eqref{eq:trace-reconstruction}
to eliminate $Q_0-2Q_L$ and the background relation
$\rho_t+\rho_r+2\rho_o=0$, we obtain
\begin{align}
 0={}&\frac{\Lambda}{2r^2}H_0-\frac{H_2}{r^2}-Q_2
 -\frac Br H_0'
 \nonumber\\
 &+B\left(\frac u2+\frac1r\right)K'
 +\frac{2\sigma B}{rA}H_1
 \nonumber\\
 &-\left(\frac{\lambda}{r^2}+\frac{\sigma^2}{A}\right)K.
 \label{eq:metric-rr-reduced}
\end{align}
Using the $tr$ and $rA$ components of
Eq.~\eqref{eq:linear-metric} to eliminate $K'$ and $H_0'$
from Eq.~\eqref{eq:metric-rr-reduced},
eliminating $H_2$ using Eq.~\eqref{eq:angular-reconstruction},
and simplifying with Eq.~\eqref{eq:background-ricci-components},
we obtain
\begin{align}
  H_0=\cU(\boldsymbol x)={}&\frac{r^2}{\lambda+3rBu/2}\bigg[
 Q_2+\frac{Bu}{2\sigma}Q_1+\frac{2B}{r}\eta_1
 \nonumber\\
 &-B\left\{\frac{u}{2\sigma}
          \left(\rho_t+\frac{\Lambda}{2r^2}\right)
          +\frac{\sigma}{rA}\right\}H_1
 \nonumber\\
 &+\left(\frac{\lambda}{r^2}+\frac{\sigma^2}{A}
                    -\frac{Bu^2}{4}+\frac{Bu}{2r}\right)K
 \nonumber\\
 &+2r^2\rho_rG\bigg].
 \label{eq:h0-reconstruction}
\end{align}
Equations~\eqref{eq:angular-reconstruction},
\eqref{eq:trace-reconstruction}, and~\eqref{eq:h0-reconstruction}
express $H_0,H_2,Q_0$ in terms of $\boldsymbol x$.
Substituting these expressions into the $tr$, $tA$, and $rA$
components of Eq.~\eqref{eq:linear-metric} gives
\begin{align}
 K'=F_K(\boldsymbol x)={}&\frac{\cU(\boldsymbol x)}{r}-2rG
 +\left(\frac u2-\frac1r\right)K\nonumber\\
 &+\frac{(\rho_t+\Lambda/2r^2)H_1-Q_1}{\sigma},
 \nonumber\\
 H_1'=F_1(\boldsymbol x)={}&\frac{2\eta_0}{B}
 -\frac{u+v}{2}H_1
 \nonumber\\
 &+\frac{\sigma}{B}(\cU(\boldsymbol x)-2r^2G+K),
 \nonumber\\
 H_0'=F_0(\boldsymbol x)={}&F_K(\boldsymbol x)-u\cU(\boldsymbol x)
 \nonumber\\
 &+(r^2u+2r)G+\frac{\sigma}{A}H_1+2\eta_1.
 \label{eq:metric-first-order}
\end{align}
Using the reconstructed amplitudes, the derivative
relations~\eqref{eq:metric-first-order}, and
$H_2'=F_0(\boldsymbol x)-4rG-2r^2G'$ from
Eq.~\eqref{eq:angular-reconstruction},
we solve the $t$, $r$, and $A$ components of the divergence
constraint~\eqref{eq:bianchi-constraint} for $Q_1'$, $Q_2'$, and
$\eta_1'$, respectively, obtaining
\begin{equation}
 \begin{aligned}
 (t):\quad Q_1'&=F_t(\boldsymbol x),\\
 (r):\quad Q_2'&=F_r(\boldsymbol x,G'),\\
 (A):\quad \eta_1'&=F_A(\boldsymbol x),
 \end{aligned}
 \label{eq:bianchi-first-order}
\end{equation}
In the $rr$ component of Eq.~\eqref{eq:linear-tensor}, the
second derivatives of $Q_2$ and $H_2$ occur through
$(Q_2-\rho_rH_2)''$. To avoid introducing $G''$ upon differentiation,
we rewrite the $r$-component relation for $Q_2'$ in
Eq.~\eqref{eq:bianchi-first-order} as a relation for
$(Q_2-\rho_rH_2)'$, which is independent of $G'$:
\begin{align}
 (Q_2-\rho_rH_2)'={}&F_r(\boldsymbol x,0)
 -\rho_rF_0(\boldsymbol x)
 \nonumber\\
 &+4r\rho_rG-\rho_r'H_2.
 \label{eq:radial-combination-derivative}
\end{align}

On a background satisfying Eq.~\eqref{eq:auxiliary-tensor-eom},
the metric equation~\eqref{eq:linear-metric} and constraints
\eqref{eq:trace-constraint} and~\eqref{eq:bianchi-constraint}
imply $\bar g^{\mu\nu}\delta\cF_{\mu\nu}=0$ and
$\bar\nabla^\mu\delta\cF_{\mu\nu}=0$.
The corresponding radial identities are
\begin{align}
 \mathcal A_{tt}={}&
 \mathcal A_{rr}
 +2\mathcal A_L,
 \nonumber\\
 \left(u-\frac2r\right)\mathcal A_L
 ={}&-\mathcal A_{rr}'
 -\left(u+\frac2r\right)\mathcal A_{rr}
 \nonumber\\
 &+\frac{\sigma}{A}\mathcal A_{tr}
 +\frac{\Lambda}{r^2}\mathcal A_{rA},
 \nonumber\\
 \mathcal A_{tA}={}&
 \frac{r^2}{\Lambda}\bigg[B\bigg(
 \mathcal A_{tr}'
 +\left(\frac{u+v}{2}+\frac2r\right)
 \mathcal A_{tr}\bigg)\nonumber\\
 &\qquad-\sigma\mathcal A_{tt}\bigg],
 \nonumber\\
 \lambda\mathcal A_T={}&
 B\left[\mathcal A_{rA}'
 +\left(\frac{u+v}{2}+\frac2r\right)
 \mathcal A_{rA}\right]\nonumber\\
 &-\frac{\sigma}{A}\mathcal A_{tA}
 +\mathcal A_L.
 \label{eq:auxiliary-component-identities}
\end{align}
Thus, for $\ell\ge2$,
$\mathcal A_{tr}
=\mathcal A_{rr}
=\mathcal A_{rA}=0$
implies that all remaining components vanish wherever
$u\ne2/r$.
To close the first-order system, we use these three
components of Eq.~\eqref{eq:linear-tensor}, whose
second-derivative terms are
$B(Q_1''-\rho_tH_1'')$,
$B[(Q_2-\rho_rH_2)''+\rho_tH_0''-2\rho_oK'']$, and
$B\eta_1''$, respectively.
Taking radial derivatives of Eq.~\eqref{eq:metric-first-order},
the $t$ and $A$ components of Eq.~\eqref{eq:bianchi-first-order},
and Eq.~\eqref{eq:radial-combination-derivative} for the
$r$ component, we obtain
\begin{align}
 &H_0''=F_0',\qquad H_1''=F_1',\qquad K''=F_K',
 \nonumber\\
 &Q_1''=F_t',\qquad \eta_1''=F_A',
 \nonumber\\
 &(Q_2-\rho_rH_2)''=\bigl[F_r(\boldsymbol x,0)
 -\rho_rF_0(\boldsymbol x)
 \nonumber\\
 &\qquad\qquad +4r\rho_rG-\rho_r'H_2\bigr]'.
 \label{eq:auxiliary-derivative-substitutions}
\end{align}
The total radial derivatives act on both the background
coefficients and the perturbation amplitudes.
Substituting Eq.~\eqref{eq:auxiliary-derivative-substitutions}
into $\mathcal A_{tr}
=\mathcal A_{rr}
=\mathcal A_{rA}=0$ and expressing
$H_0,H_2,Q_0,H_0',H_2'$ in terms of $\boldsymbol x$ and
$\boldsymbol x'$ using the preceding relations, we obtain
the expressions
$\widehat{\mathcal A}_{tr},
\widehat{\mathcal A}_{rr},
\widehat{\mathcal A}_{rA}$,
which are linear in $\boldsymbol x$ and $\boldsymbol x'$.

Eliminating $H_1',K',Q_1',Q_2',\eta_1'$ using
Eqs.~\eqref{eq:metric-first-order}
and~\eqref{eq:bianchi-first-order}, we write the resulting
auxiliary-field equations as
\begin{equation*}
 \widehat{\mathcal A}_i
 (\boldsymbol x,\eta_0',Q_L',G')=0,
 \qquad i\in\{tr,rr,rA\},
\end{equation*}
retaining the same notation for the reduced expressions.
Separating the terms involving the remaining derivatives
from those depending only on $\boldsymbol x$ and using
the background Bianchi identity
$\rho_r'+u(\rho_r-\rho_t)/2+2(\rho_r-\rho_o)/r=0$,
we obtain
\begin{equation}
 \begin{pmatrix}
 \Lambda/r^2&2\sigma&0\\
 0&B(2/r-u)&0\\
 \sigma/A&-1&\lambda
 \end{pmatrix}
 \begin{pmatrix}\eta_0'\\Q_L'\\G'\end{pmatrix}
 =
 \begin{pmatrix}
 b_{tr}(\boldsymbol x)\\
 b_{rr}(\boldsymbol x)\\
 b_{rA}(\boldsymbol x)
 \end{pmatrix},
 \label{eq:remaining-derivative-matrix}
\end{equation}
where $b_i(\boldsymbol x)=
-\widehat{\mathcal A}_i(\boldsymbol x,0,0,0)$
for $i\in\{tr,rr,rA\}$.
Solving Eq.~\eqref{eq:remaining-derivative-matrix} gives
\begin{align}
 Q_L'=F_L(\boldsymbol x)
 &={}\frac{b_{rr}(\boldsymbol x)}{B(2/r-u)},
 \nonumber\\
 \eta_0'=F_{\eta_0}(\boldsymbol x)
 &={}\frac{r^2}{\Lambda}
 \left[b_{tr}(\boldsymbol x)-2\sigma F_L(\boldsymbol x)\right],
 \nonumber\\
 G'=F_G(\boldsymbol x)
 &={}\frac1\lambda\bigg[
 b_{rA}(\boldsymbol x)
 \nonumber\\
 &\qquad-\frac{\sigma}{A}F_{\eta_0}(\boldsymbol x)
 +F_L(\boldsymbol x)\bigg].
 \label{eq:remaining-first-order}
\end{align}
Combining Eqs.~\eqref{eq:metric-first-order},
\eqref{eq:bianchi-first-order}, and
\eqref{eq:remaining-first-order}, we obtain the closed
first-order radial system
\begin{equation}
 \boldsymbol x'=
 \begin{pmatrix}
 F_1(\boldsymbol x)\\
 F_K(\boldsymbol x)\\
 F_t(\boldsymbol x)\\
 F_r(\boldsymbol x,F_G(\boldsymbol x))\\
 F_{\eta_0}(\boldsymbol x)\\
 F_A(\boldsymbol x)\\
 F_L(\boldsymbol x)\\
 F_G(\boldsymbol x)
 \end{pmatrix}
 =\mathsf L(r,\omega)\boldsymbol x,
 \label{eq:radial-state}
\end{equation}
where the rows of $\mathsf L$ are the coefficients of
$\boldsymbol x$ in the corresponding expressions.

\subsubsection{Dipole}
We set $\Lambda=2$ and $\lambda=0$.
The $(AB)_T$ components of Eqs.~\eqref{eq:linear-metric}
and~\eqref{eq:linear-tensor} are absent, and
$\mathcal A_T$ does
not occur.
The first three identities in
Eq.~\eqref{eq:auxiliary-component-identities}
are sufficient to determine the remaining components
as for $\ell\ge2$, and the last identity is then
automatically satisfied.
To retain the form of Eq.~\eqref{eq:angular-reconstruction},
we introduce $g_d=(H_0-H_2)/(2r^2)$, so that
\begin{equation}
 H_2=H_0-2r^2g_d.
 \label{eq:dipole-angular-reconstruction}
\end{equation}
We collect the radial amplitudes into
\begin{equation}
 \boldsymbol x=(H_1,K,Q_1,Q_2,\eta_0,\eta_1,Q_L,g_d)^T.
 \label{eq:dipole-state}
\end{equation}

The trace reconstruction~\eqref{eq:trace-reconstruction}
and the reduced metric relation~\eqref{eq:metric-rr-reduced}
remain valid. Repeating the metric reduction with
Eq.~\eqref{eq:dipole-angular-reconstruction} gives
Eqs.~\eqref{eq:h0-reconstruction} and~\eqref{eq:metric-first-order},
with $\Lambda=2$, $\lambda=0$, and $G$ replaced by $g_d$
in the reconstructed expressions. Using the dipole harmonic
decomposition and Eq.~\eqref{eq:dipole-angular-reconstruction},
the $t$, $r$, and $A$ components of
Eq.~\eqref{eq:bianchi-constraint} then give
\begin{align}
 Q_1'&=F_t(\boldsymbol x),\nonumber\\
 Q_2'&=F_r(\boldsymbol x,0)-2r^2\rho_rg_d',
 \nonumber\\
 \eta_1'&=F_A(\boldsymbol x).
 \label{eq:dipole-divergence-relations}
\end{align}

Using the dipole counterparts of
Eqs.~\eqref{eq:radial-combination-derivative}
and~\eqref{eq:auxiliary-derivative-substitutions},
obtained from Eq.~\eqref{eq:dipole-angular-reconstruction}
and the corresponding first-derivative relations,
we reduce the $tr$, $rr$, and $rA$ components of
Eq.~\eqref{eq:linear-tensor} in the same way.
Eliminating $H_1',K',Q_1',Q_2',\eta_1'$ gives
the dipole counterpart of
Eq.~\eqref{eq:remaining-derivative-matrix},
\begin{equation}
 \begin{pmatrix}
 2/r^2&2\sigma&0\\
 0&B(2/r-u)&0\\
 \sigma/A&-1&0
 \end{pmatrix}
 \begin{pmatrix}
 \eta_0'\\Q_L'\\g_d'
 \end{pmatrix}
 =
 \begin{pmatrix}
 b_{tr}(\boldsymbol x)\\
 b_{rr}(\boldsymbol x)\\
 b_{rA}(\boldsymbol x)
 \end{pmatrix},
 \label{eq:dipole-remaining-derivatives}
\end{equation}
where $b_i(\boldsymbol x)=
-\widehat{\mathcal A}_i(\boldsymbol x,0,0,0)$
for $i\in\{tr,rr,rA\}$, evaluated using the dipole reconstruction.
Unlike the higher-multipole case, the coefficient matrix
has rank two, and $g_d'$ is absent from all three equations.
Solving the first and third rows of
Eq.~\eqref{eq:dipole-remaining-derivatives} gives
\begin{align}
 \eta_0'=F_{\eta_0}(\boldsymbol x)
 &=\frac{b_{tr}(\boldsymbol x)+2\sigma b_{rA}(\boldsymbol x)}
 {2/r^2+2\sigma^2/A},
 \nonumber\\
 Q_L'=F_L(\boldsymbol x)
 &=\frac{\sigma b_{tr}(\boldsymbol x)/A
       -2b_{rA}(\boldsymbol x)/r^2}
 {2/r^2+2\sigma^2/A}.
 \label{eq:dipole-remaining-first-order}
\end{align}
Substituting $Q_L'=F_L(\boldsymbol x)$ into the second
row of Eq.~\eqref{eq:dipole-remaining-derivatives} yields
the algebraic constraint
\begin{equation}
 B(2/r-u)F_L(\boldsymbol x)-b_{rr}(\boldsymbol x)
 =\boldsymbol z_0\boldsymbol x=0,
 \label{eq:dipole-primary}
\end{equation}
where $\boldsymbol z_0$ denotes the corresponding coefficients.

The coefficient matrix of $\boldsymbol x'$ in the eight
equations thus has rank 7, leaving $g_d'$ undetermined.
We may therefore write
\begin{equation}
 \boldsymbol x'=\mathsf L_p\boldsymbol x+\boldsymbol n g_d',
 \label{eq:dipole-free-derivative}
\end{equation}
with
\begin{equation}
 \begin{aligned}
 \mathsf L_p\boldsymbol x&=
 \begin{pmatrix}
 F_1(\boldsymbol x)\\
 F_K(\boldsymbol x)\\
 F_t(\boldsymbol x)\\
 F_r(\boldsymbol x,0)\\
 F_{\eta_0}(\boldsymbol x)\\
 F_A(\boldsymbol x)\\
 F_L(\boldsymbol x)\\
 0
 \end{pmatrix},\\
 \boldsymbol n&=(0,0,0,-2r^2\rho_r,0,0,0,1)^T.
 \end{aligned}
\end{equation}

We now impose the residual gauge condition
\eqref{eq:dipole-gauge}.
Using Eqs.~\eqref{eq:h0-reconstruction}
and~\eqref{eq:metric-first-order},
the gauge condition and its first radial derivative give
\begin{align}
 0=\Upsilon&=\cU(\boldsymbol x)+\frac{ru}{2}K
 =\boldsymbol\upsilon_0\boldsymbol x,
 \nonumber\\
 0=\Upsilon'&=F_0(\boldsymbol x)
 +\left(\frac{ru}{2}\right)'K
 +\frac{ru}{2}F_K(\boldsymbol x)
 \nonumber\\
 &=\boldsymbol\upsilon_1\boldsymbol x,
 \label{eq:dipole-gauge-rows}
\end{align}
where $\boldsymbol\upsilon_0$ and $\boldsymbol\upsilon_1$
denote the corresponding coefficients.
Differentiating the second relation and using
Eq.~\eqref{eq:dipole-free-derivative}, we obtain
\begin{align}
 0=\Upsilon''&=
 (\boldsymbol\upsilon_1'
 +\boldsymbol\upsilon_1\mathsf L_p)\boldsymbol x
 +\boldsymbol\upsilon_1\boldsymbol n g_d'
 \nonumber\\
 &=\boldsymbol\upsilon_2\boldsymbol x
 +\boldsymbol\upsilon_1\boldsymbol n g_d',
\end{align}
where $\boldsymbol\upsilon_2=
\boldsymbol\upsilon_1'+\boldsymbol\upsilon_1\mathsf L_p$. Since $\cU(\boldsymbol n)=0$,
$F_K(\boldsymbol n)=-2r$, and
$F_0(\boldsymbol n)=r^2u$, we have
$\boldsymbol\upsilon_1\boldsymbol n=0$.
Thus $\Upsilon''=0$ gives another algebraic constraint,
\begin{equation}
 \boldsymbol\upsilon_2\boldsymbol x=0.
 \label{eq:dipole-second-gauge-derivative}
\end{equation}

Combining the algebraic constraint~\eqref{eq:dipole-primary}
with the gauge constraints~\eqref{eq:dipole-gauge-rows}
and~\eqref{eq:dipole-second-gauge-derivative}, we have
\begin{equation}
 \mathsf Z\boldsymbol x=0,\qquad
 \mathsf Z=
 \begin{pmatrix}
 \boldsymbol z_0\\
 \boldsymbol\upsilon_0\\
 \boldsymbol\upsilon_1\\
 \boldsymbol\upsilon_2
 \end{pmatrix}.
 \label{eq:dipole-constraint-matrix}
\end{equation}
We partition the radial state into
\begin{equation}
 \begin{gathered}
 \boldsymbol d=(H_1,K,Q_1,Q_2)^T,\qquad
 \boldsymbol z=(\eta_0,\eta_1,Q_L,g_d)^T,\\
 \boldsymbol x=(\boldsymbol d^T,\boldsymbol z^T)^T,
 \qquad
 \mathsf Z=(\mathsf Z_d\ \mathsf Z_f).
 \end{gathered}
 \label{eq:dipole-partition}
\end{equation}
Therefore, Eq.~\eqref{eq:dipole-constraint-matrix}
becomes $\mathsf Z_d\boldsymbol d+\mathsf Z_f\boldsymbol z=0$.
Where $\mathsf Z_d$ is invertible,
$\operatorname{rank}\mathsf Z=4$, and the radial state
can be reconstructed from the four independent amplitudes as
\begin{align}
 \boldsymbol d&=-\mathsf Z_d^{-1}\mathsf Z_f\boldsymbol z,
 \nonumber\\
 \boldsymbol x&=\mathsf E_d\boldsymbol z,\qquad
 \mathsf E_d=
 \begin{pmatrix}
 -\mathsf Z_d^{-1}\mathsf Z_f\\
 \Id_4
 \end{pmatrix}.
 \label{eq:dipole-embedding}
\end{align}

To determine the remaining derivative $g_d'$,
we differentiate Eq.~\eqref{eq:dipole-second-gauge-derivative}
and use Eq.~\eqref{eq:dipole-free-derivative}, obtaining
\begin{equation}
 g_d'=F_d(\boldsymbol x)=
 -\frac{(\boldsymbol\upsilon_2'
 +\boldsymbol\upsilon_2\mathsf L_p)\boldsymbol x}
 {\boldsymbol\upsilon_2\boldsymbol n},
 \label{eq:dipole-final-derivative}
\end{equation}
where the denominator reduces to
\begin{equation}
 \begin{aligned}
 \boldsymbol\upsilon_2\boldsymbol n
 &=\boldsymbol\upsilon_1(\mathsf L_p\boldsymbol n-\boldsymbol n')\\
 &=-\frac{1}{B}\left(ru+\frac{2r^2\sigma^2}{A}\right),
 \end{aligned}
\end{equation}
with the first equality following from the definition of
$\boldsymbol\upsilon_2$ and
$(\boldsymbol\upsilon_1\boldsymbol n)'=0$.

Finally, using Eq.~\eqref{eq:dipole-embedding}, the four
independent amplitudes obey the closed first-order
radial system
\begin{equation}
 \boldsymbol z'=
 \begin{pmatrix}
 F_{\eta_0}(\mathsf E_d\boldsymbol z)\\
 F_A(\mathsf E_d\boldsymbol z)\\
 F_L(\mathsf E_d\boldsymbol z)\\
 F_d(\mathsf E_d\boldsymbol z)
 \end{pmatrix}
 =\mathsf L_d(r,\omega)\boldsymbol z,
 \label{eq:dipole-reduced-state}
\end{equation}
where the rows of $\mathsf L_d$ are the coefficients of
$\boldsymbol z$ in the corresponding expressions.

\subsection{Master equations}
\label{sec:master-system}

To obtain the second-order master equations, we partition
the radial states into the master variables and the
remaining amplitudes. For $\ell\ge2$, we choose
\begin{equation}
 \begin{aligned}
 \Ps_\ell&=(K,Q_L,\eta_1,G)^T,\\
 \boldsymbol w&=(H_1,Q_1,Q_2,\eta_0)^T.
 \end{aligned}
 \label{eq:master-multipole}
\end{equation}
For $\ell=1$, the corresponding partition is
\begin{equation}
 \Ps_1=(Q_L,\eta_1)^T,\qquad
 \boldsymbol w=(\eta_0,g_d)^T.
 \label{eq:master-dipole}
\end{equation}
Reordering the state in Eq.~\eqref{eq:radial-state} or
\eqref{eq:dipole-reduced-state} gives the block system
\begin{equation}
 \begin{pmatrix}\Ps_\ell'\\\boldsymbol w'\end{pmatrix}
 =
 \begin{pmatrix}
  \mathsf L_{11}&\mathsf L_{12}\\
  \mathsf L_{21}&\mathsf L_{22}
 \end{pmatrix}
 \begin{pmatrix}\Ps_\ell\\\boldsymbol w\end{pmatrix},
 \label{eq:block-system}
\end{equation}
where $\mathsf L_{ij}$ are the $N\times N$ blocks of the
reordered matrix $\mathsf L$ or $\mathsf L_d$, with $N=2$
for $\ell=1$ and $N=4$ for $\ell\ge2$.
Where $\mathsf L_{12}$ is invertible, the first block row
gives
\begin{equation}
 \boldsymbol w=\mathsf L_{12}^{-1}
                  (\Ps_\ell'-\mathsf L_{11}\Ps_\ell).
 \label{eq:auxiliary-reconstruction}
\end{equation}
Differentiating the first block row and using both rows
of Eq.~\eqref{eq:block-system} yields
\begin{align}
 \Ps_\ell''={}&(\mathsf L_{11}'+\mathsf L_{11}^{\,2}
 +\mathsf L_{12}\mathsf L_{21})\Ps_\ell
 +\mathsf J\boldsymbol w,\nonumber\\
 \mathsf J={}&\mathsf L_{11}\mathsf L_{12}+\mathsf L_{12}'
 +\mathsf L_{12}\mathsf L_{22}.
\end{align}
Eliminating $\boldsymbol w$ using
Eq.~\eqref{eq:auxiliary-reconstruction}, we obtain the
coupled second-order master equations
\begin{equation}
 \Ps_\ell''+\mathsf P_\ell(r,\omega)\Ps_\ell'
                   +\mathsf Q_\ell(r,\omega)\Ps_\ell=0,
 \label{eq:master}
\end{equation}
with
\begin{align}
 \mathsf P_\ell&=-\mathsf J\mathsf L_{12}^{-1},\nonumber\\
 \mathsf Q_\ell&=\mathsf J\mathsf L_{12}^{-1}\mathsf L_{11}
 -\mathsf L_{11}'-\mathsf L_{11}^{\,2}
 -\mathsf L_{12}\mathsf L_{21}.
 \label{eq:master-matrices}
\end{align}
The coefficient matrices depend on $A,B$ and their radial
derivatives, as well as on $\ell$, $\mu$, and $\omega$.
Equation~\eqref{eq:auxiliary-reconstruction}, together with
the algebraic reconstructions
in Sec.~\ref{sec:radial-reduction}, determines all perturbation
amplitudes in terms of $\Ps_\ell$ and $\Ps_\ell'$.
The master system applies to both black-hole branches
introduced in Sec.~\ref{sec:black-hole-solution}.

\subsection{Schwarzschild background and mode families}
\label{sec:schwarzschild-limit}

On the Schwarzschild background, $\bar R_{\mu\nu}=0$ and hence
$\bar f_{\mu\nu}=0$.
Eqs~\eqref{eq:linear-metric}--\eqref{eq:bianchi-constraint}
then reduce to
\begin{align}
 \delta R_{\mu\nu}[h]&=-\mu^2\delta f_{\mu\nu},\nonumber\\
 (\bar\Box-\mu^2)\delta f_{\mu\nu}
      +2\bar R_{\mu\rho\nu\sigma}\delta f^{\rho\sigma}&=0,\nonumber\\
 \bar g^{\mu\nu}\delta f_{\mu\nu}=0,\qquad
 \bar\nabla^\mu\delta f_{\mu\nu}&=0.
 \label{eq:schwarzschild-spin2}
\end{align}
The auxiliary-field perturbation obeys a massive spin-2 equation
independent of $h_{\mu\nu}$ and acts as a source in the metric
equation~\cite{Brito:2013wya,Antoniou:2026nhh}. To isolate the massless sector, we introduce
\begin{equation}
 h^{(0)}_{\mu\nu}=h_{\mu\nu}-2\delta f_{\mu\nu}.
 \label{eq:massless-metric}
\end{equation}
Since $\delta f_{\mu\nu}$ is transverse and trace free, we have
\begin{equation}
 \begin{aligned}
 \delta R_{\mu\nu}[h^{(0)}]
 &=\delta R_{\mu\nu}[h]+\bar\Box\delta f_{\mu\nu}
     +2\bar R_{\mu\rho\nu\sigma}\delta f^{\rho\sigma}\\
 &=\delta R_{\mu\nu}[h]+\mu^2\delta f_{\mu\nu}=0.
 \end{aligned}
 \label{eq:massless-einstein}
\end{equation}
Thus, $h^{(0)}_{\mu\nu}$ satisfies the linearized vacuum Einstein
equation $\delta G_{\mu\nu}[h^{(0)}]=0$ and decouples from the
massive spin-2 perturbation.

For $\ell\ge2$, since $h_{\mu\nu}$ is already in the
Regge--Wheeler gauge, the mixed-angular and trace-free
angular components of $h^{(0)}_{\mu\nu}$ arise from
$\delta f_{\mu\nu}$, with amplitudes
$(j_t^{(0)},j_r^{(0)},\widetilde G^{(0)})
=2(\eta_0,\eta_1,G)/\mu^2$.
Transforming $h^{(0)}_{\mu\nu}$ to the Regge--Wheeler gauge,
$j_t^{(0)}=j_r^{(0)}=\widetilde G^{(0)}=0$, gives the
angular-trace amplitude
\begin{equation}
 \mathcal K_0=K+\frac{2}{\mu^2}
 \left(Q_L+\frac{\Lambda}{2}G-\frac{2F}{r}\eta_1+FrG'\right).
 \label{eq:massless-channel}
\end{equation}
With $H_2^{(0)}$ denoting the $rr$ amplitude of
$h^{(0)}_{\mu\nu}$ in this gauge, normalized as in
Eq.~\eqref{eq:metric-harmonics}, the Zerilli function~\cite{Moncrief:1974am,Martel:2005ir} is
\begin{equation}
 Z=\frac{r}{\lambda+1}
      \left[\mathcal K_0+
       \frac{F}{\lambda+3M/r}
                (H_2^{(0)}-r\mathcal K_0')\right],
 \label{eq:zerilli-transform}
\end{equation}
The function $Z$ satisfies the standard Zerilli
equation~\cite{Zerilli:1970se},
\begin{equation}
 \frac{\dd^2 Z}{\dd r_*^2}+(\omega^2-V_Z)Z=0,
 \label{eq:zerilli}
\end{equation}
where the tortoise coordinate is defined by
$\dd r_*/\dd r=1/\sqrt{AB}$, which reduces to $1/F$
on Schwarzschild. The effective potential,
\begin{equation}
 \begin{aligned}
 V_Z(r)={}&\frac{2F}{r^3(\lambda r+3M)^2}\\
 &\times\big[\lambda^2(\lambda+1)r^3+3\lambda^2Mr^2\\
 &\hspace{2.7em}+9\lambda M^2r+9M^3\big],
 \end{aligned}
 \label{eq:zerilli-potential}
\end{equation}
is independent of $\mu$, so the massless channel has
the Schwarzschild QNM spectrum of GR for any $\mu$.

The massive spin-2 sector is governed by coupled equations
for $(Q_L,\eta_1,G)$ when $\ell\ge2$ and for $(Q_L,\eta_1)$
when $\ell=1$~\cite{Antoniou:2026nhh}.
At fixed $r_h=2M$, we set $p=0$ in the homogeneous
massive subsystem of Eq.~\eqref{eq:schwarzschild-spin2}
to obtain
\begin{equation}
 \begin{gathered}
 \bar\Box\delta f_{\mu\nu}
       +2\bar R_{\mu\rho\nu\sigma}\delta f^{\rho\sigma}=0,\\
 \bar\nabla^\mu\delta f_{\mu\nu}=0,\qquad
 \bar g^{\mu\nu}\delta f_{\mu\nu}=0.
 \end{gathered}
 \label{eq:zero-mass-tt}
\end{equation}
To decouple the resulting radial system, we introduce new
master fields $\Phi_a$ as linear combinations of the massive-sector
master variables and their first radial derivatives, as detailed
in Appendix~\ref{app:zero-mass-projections}. The system then reduces to two independent wave equations
for $\ell=1$ and three for $\ell\ge2$~\cite{Brito:2013wya},
each of the form
\begin{equation}
 \frac{\dd^2\Phi_a}{\dd r_*^2}
       +\bigl[\omega^2-V_a^{(\ell)}(r)\bigr]\Phi_a=0.
 \label{eq:zero-mass-waves}
\end{equation}
For both multipole sectors, two of the effective potentials are
\begin{equation}
 V_S^{(\ell)}=F\left(\frac{2(\lambda+1)}{r^2}
                         +\frac{2M}{r^3}\right),
 \qquad
 V_V^{(\ell)}=\frac{2F(\lambda+1)}{r^2},
 \label{eq:zero-mass-potentials}
\end{equation}
which coincide with those of a massless scalar field and an
electromagnetic field on Schwarzschild, respectively.
For $\ell\ge2$, the third potential is the Zerilli potential
$V_T^{(\ell)}=V_Z$ given in Eq.~\eqref{eq:zerilli-potential}.
The QNM spectrum of the tensor channel therefore coincides
with that of the independent massless metric perturbation
at $p=0$.

We label the massive spin-2 QNM families Scalar, Vector,
and Tensor according to the spectra they approach
as $p\to0$~\cite{Antoniou:2026nhh,OuldElHadj:2024psw}.
On the non-Schwarzschild branch, where the perturbation
channels are coupled, we retain these labels for the families
continuously connected to their Schwarzschild counterparts
at the bifurcation and use massless-led for the family
connected to the Zerilli mode.

\subsection{Boundary conditions and spectral calculations}
\label{sec:boundary-conditions}

Near the horizon, we use the variables
\begin{equation}
 \boldsymbol\Phi_H=
 \begin{cases}
 (Q_L,\sqrt{AB}\,\eta_1)^T,&\ell=1,\\
 (K,Q_L,\sqrt{AB}\,\eta_1,G)^T,&\ell\ge2,
 \end{cases}
 \label{eq:horizon-variables}
\end{equation}
in which the factor $\sqrt{AB}$ accounts for the radial index
of $\delta f_{rA}$ in coordinates regular at the future horizon.
Both spectral problems require ingoing waves there,
\begin{equation}
 \boldsymbol\Phi_H=e^{-\ii\omega r_*}
    \left[\boldsymbol a_0+O(r-r_h)\right],
 \qquad r_*\to-\infty,
 \label{eq:ingoing}
\end{equation}
which leaves $N$ free amplitudes in $\boldsymbol a_0$.

On the non-Schwarzschild branch, the background Ricci
tensor decays exponentially at large $r$ due to the
Yukawa tail, and the massless and massive channels
decouple asymptotically. For $\ell\ge2$, the asymptotic
massless channel is described by
\begin{equation*}
 \mathcal K_\infty=K+\frac{2}{\mu^2}
 \left(Q_L+\frac{\Lambda}{2}G-\frac{2B}{r}\eta_1+BrG'\right),
\end{equation*}
which reduces to $\mathcal K_0$ in
Eq.~\eqref{eq:massless-channel} on Schwarzschild.
We therefore use the asymptotic variables
\begin{equation}
 \boldsymbol\Phi_\infty=
 \begin{cases}
 (rQ_L,\eta_1)^T,&\ell=1,\\
 (\mathcal K_\infty,rQ_L,\eta_1,rG)^T,&\ell\ge2.
 \end{cases}
 \label{eq:infinity-variables}
\end{equation}
From the asymptotic equations
\eqref{eq:infinity-operator}
and~\eqref{eq:infinity-operator-series}, the outgoing ($+$)
and incoming ($-$) radial factors for the massless and
massive channels are, respectively,
\begin{align}
 \mathcal E_0^\pm&=e^{\pm\ii\omega r}
                        (r/r_h)^{\pm2\ii M\omega},\nonumber\\
 \mathcal E_\mu^\pm&=e^{\pm\ii kr}(r/r_h)^{\pm\ii\chi},
 \nonumber\\
 k^2&=\omega^2-\mu^2,\qquad
 \chi=\frac{M(2\omega^2-\mu^2)}{k}.
 \label{eq:infinity-phases}
\end{align}
The power-law factors arise from the long-range Coulomb
terms in the radial equations.

For both QNMs and QBSs, the massless channel for $\ell\ge2$
satisfies the outgoing condition $\mathcal E_0^+$.
The two spectral problems differ in the boundary conditions
imposed on the massive channels. For QNMs, these channels
are also purely outgoing, with radial factor $\mathcal E_\mu^+$.
We fix the outgoing branch by choosing $k>0$ for real
$\omega>\mu$ and continue it analytically to complex $\omega$.

For QBSs, the massive channels instead decay exponentially
at infinity~\cite{Brito:2013wya}. On the decaying branch $k=\ii\varkappa$,
the radial factor takes the form
\begin{equation}
 \begin{aligned}
 \mathcal E_\mu^{\rm dec}&=e^{-\varkappa r}(r/r_h)^\nu,
 \qquad
 \nu=\frac{M(2\omega^2-\mu^2)}{\varkappa},\\
 \varkappa&=\sqrt{\mu^2-\omega^2},\qquad
 \operatorname{Re}\varkappa>0.
 \end{aligned}
 \label{eq:qbs-condition}
\end{equation}
On Schwarzschild, the QBSs belong to the decoupled massive
sector, whereas on the non-Schwarzschild branch, coupling
to the massless channel for $\ell\ge2$ allows them to acquire
an outgoing radiative component.
Appendix~\ref{app:boundary-expansions} gives the boundary
expansions.

We solve the spectral problems on Schwarzschild using a scalar continued fraction for the massless Zerilli QNMs and matrix continued fractions for the two- and three-channel massive subsystems~\cite{Leaver:1985ax,Pani:2013pma}.
On the non-Schwarzschild branch, we use direct integration and matching, with complex radial contours chosen according to the asymptotic behavior of the perturbations.
Starting from the Schwarzschild frequencies at the bifurcation, we follow each mode family as $p$ varies. 
The two numerical methods are detailed in Appendices~\ref{app:continued-fractions} and~\ref{app:integration-matching}.
Convergence tests and a comparison of the two methods are presented in Appendix~\ref{app:validation}.

\begin{figure}[!tbp]
 \centering
\includegraphics[width=\columnwidth]{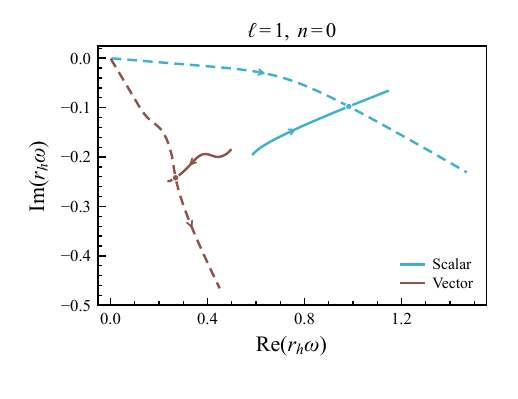}\\
\includegraphics[width=\columnwidth]{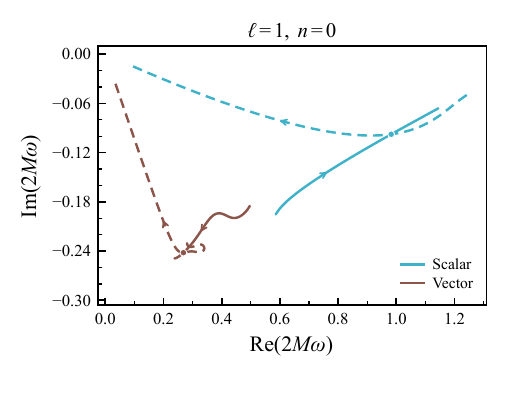}
 \caption{Complex frequencies of the fundamental polar QNMs with
 $\ell=1$ on the Schwarzschild (solid) and non-Schwarzschild (dashed)
 branches, expressed in units of $r_h^{-1}$ in the upper panel and $(2M)^{-1}$ in the lower panel. The curves trace increasing $p$ from $p=0.005$ to $p\simeq1.127$. The dots mark the common frequencies at $p_c$.}
 \label{fig:qnm-schwarzschild-l1}
\end{figure}

\begin{figure}[!tbp]
 \centering
 \includegraphics[width=\columnwidth]{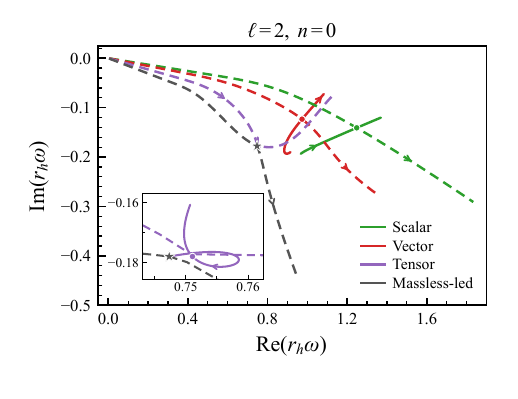}\\
\includegraphics[width=\columnwidth]{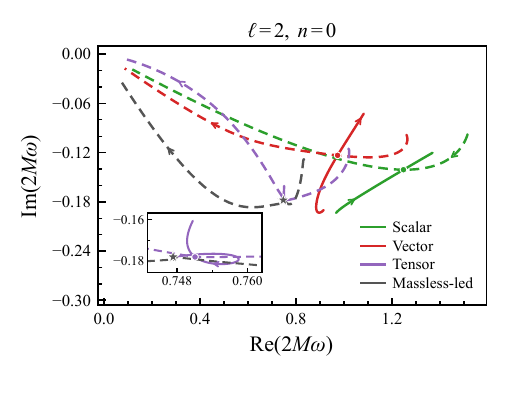}
 \caption{Complex frequencies of the fundamental polar QNMs with
 $\ell=2$ on the Schwarzschild (solid) and non-Schwarzschild (dashed)
 branches, expressed in units of $r_h^{-1}$ in the upper panel and $(2M)^{-1}$ in the lower panel. The curves trace increasing $p$ from $p=0.005$ to $p\simeq1.127$. The dots mark the common frequencies at $p_c$. The star marks the fundamental Zerilli frequency and the corresponding non-Schwarzschild massless-led frequency at $p_c$. The insets resolve the Schwarzschild Tensor loop and the nearby Tensor and massless-led trajectories.}
 \label{fig:qnm-schwarzschild-l2}
\end{figure}

\section{Quasinormal modes}
\label{sec:qnm}

For each massive QNM family defined in Sec.~\ref{sec:schwarzschild-limit}, we follow the branch connected to the corresponding fundamental ($n=0$) mode on Schwarzschild at $p=0$. We compute the Scalar and Vector families for $\ell=1$, and the Scalar, Vector, and Tensor families together with the fundamental massless mode for $\ell=2$. The numerical results are shown in units of both $r_h$ and $2M$ in Figs.~\ref{fig:qnm-schwarzschild-l1} and~\ref{fig:qnm-schwarzschild-l2}, because there are two different limits as $p$ approaching $0$. At fixed $\mu$, $r_h$ approaches to $0$ at the small-$p$ limit, in which case the Schwarzschild solution approaches to Minkowski spacetime at $r > 0$ and the non-Schwarzschild solution approaches to a naked singularity with finite mass. On the other hand, at fixed $r_h$, the small-$p$ limit corresponds to $\mu$ approaches to $0$, in which case quadratic gravity approaches to Weyl gravity, and the Schwarzschild solution remains solutions to the Weyl gravity.\footnote{Questions about the existence of the smooth limit of  the non-Schwarzschild solution as $\mu \to 0$, and whether the limit, if it exists, is a solution to the Weyl gravity are beyond the scope of this study.} The two black-hole branches also exhibit different QNM spectra in different limits as $p$ approaches to $0$, reflecting the different length scales of their background geometries. In particular, the Scalar families do not have correspondences in Weyl gravity.

\subsection{Schwarzschild black holes}
\label{sec:qnm-schwarzschild}

On Schwarzschild, $r_h=2M$, and the QNM trajectories (solid lines) are identical in the two units shown in Figs.~\ref{fig:qnm-schwarzschild-l1} and~\ref{fig:qnm-schwarzschild-l2}.

For $\ell=1$, the Scalar and Vector frequencies approach $r_h\omega\simeq0.5859-0.1953\ii$ and $0.4965-0.1850\ii$, respectively, as $\mu\to0$, in agreement with the fundamental QNMs of massless scalar and electromagnetic fields governed by Eq.~\eqref{eq:zero-mass-waves}.
The two families respond differently to the mass term: As shown in Fig.~\ref{fig:qnm-schwarzschild-l1}, the Scalar shifts toward higher real frequencies and weaker damping as $p$ increases, whereas the Vector shifts toward lower real frequencies and eventually becomes more strongly damped.

For $\ell=2$, the massless channel decouples from the massive channels and is governed by the standard Zerilli equation \eqref{eq:zerilli}. Its fundamental frequency therefore remains at the GR value $r_h\omega=0.7473-0.1779\ii$ (denoted by the gray star) for all $p$. In the limit $\mu \to 0$, the Scalar and Vector approach the $\ell=2$ QNMs of massless scalar and electromagnetic fields, respectively. As discussed in Sec.~\ref{sec:schwarzschild-limit}, the Tensor is governed by the same Zerilli equation in this limit and is thus degenerate with the massless mode. A finite $p$ lifts this degeneracy, but the Tensor frequency remains close to the Zerilli frequency and traces a small loop in the complex plane, as shown in Fig.~\ref{fig:qnm-schwarzschild-l2}. Our results agree with those in Refs.~\cite{OuldElHadj:2024psw,Antoniou:2026nhh}.

\subsection{Non-Schwarzschild black holes}
\label{sec:qnm-nonschwarzschild}

We also follow the six QNM families from their Schwarzschild
counterparts at $p_c$ toward both smaller and larger $p$.
As shown in Figs.~\ref{fig:qnm-schwarzschild-l1}
and~\ref{fig:qnm-schwarzschild-l2}, all six families remain
damped throughout the range studied, including $p<p_c$,
where the background is unstable against monopole
perturbations~\cite{Held:2022abx}.
On the non-Schwarzschild background, the terms involving
$\bar f_{\mu\nu}$ in
Eqs.~\eqref{eq:linear-tensor}--\eqref{eq:bianchi-constraint}
couple the metric and auxiliary tensor perturbations, so that
the massless and massive spin-2 channels for $\ell=2$ are no
longer independent.
The massless-led mode is therefore governed by the coupled
perturbation equations rather than by an independent Zerilli
equation, and its frequency varies with $p$, as in the axial
sector~\cite{Antoniou:2024jku}.

The insets of Fig.~\ref{fig:qnm-schwarzschild-l2} show an
avoided crossing between the Tensor and massless-led modes
near the bifurcation.
Their frequencies approach each other in the complex plane
as $p$ increases toward $p_c$ and separate again for $p>p_c$.
Although the massless and massive channels decouple at $p_c$,
the Tensor and Zerilli frequencies are nearly degenerate there.
The small frequency separation enhances the effect of
mode coupling on the spectrum away from the
bifurcation~\cite{Takahashi:2025uwo}.

\begin{figure}[!tbp]
 \centering
 \noindent\includegraphics[width=\linewidth,trim=0 11bp 0 0,clip]
 {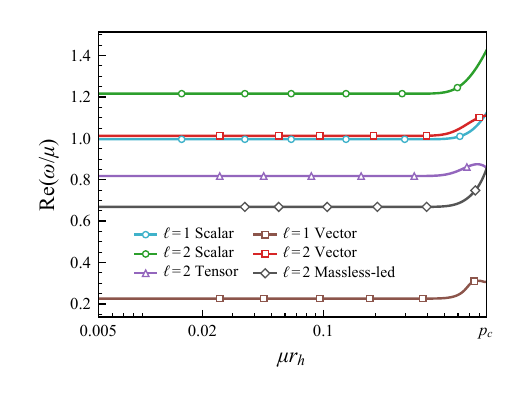}\par
 \nointerlineskip\noindent\makebox[\linewidth][l]{%
   \hspace*{.565\linewidth}\makebox[0pt][c]{\normalfont(a)}}\par
 \smallskip
 \noindent\includegraphics[width=\linewidth,trim=0 11bp 0 0,clip]
 {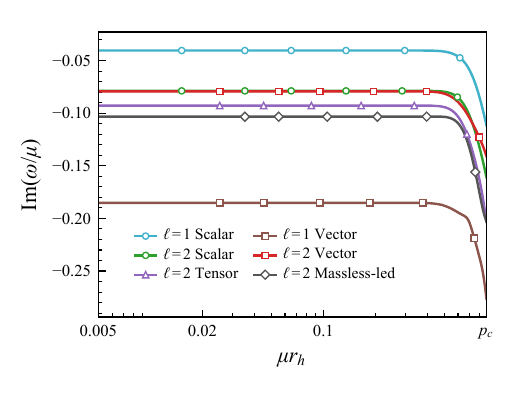}\par
 \nointerlineskip\noindent\makebox[\linewidth][l]{%
   \hspace*{.565\linewidth}\makebox[0pt][c]{\normalfont(b)}}\par
 \caption{Fundamental polar QNM frequencies on the non-Schwarzschild
 branch for $0.005\leq p\leq p_c$: (a) real and (b) imaginary parts
 in units of $\mu$. The horizontal axis is logarithmic.}
 \label{fig:qnm-ns-small-p}
\end{figure}

At fixed $\mu$, the limit $p\to0$ on the Schwarzschild branch
corresponds to $r_h=2M\to0$, and the metric approaches Minkowski
spacetime at any fixed $r>0$.
At fixed $r/r_h$, the effective potentials of the massless wave
equations~\eqref{eq:zero-mass-waves} scale as $r_h^{-2}$, so that
$r_h\omega$ approaches a nonzero constant for each family.
In contrast, on the non-Schwarzschild branch, the ADM mass
approaches $M\simeq0.623/\mu$ as the horizon shrinks.
The asymptotic geometry therefore retains a finite mass
scale $M\sim\mu^{-1}$, which becomes much larger than $r_h$.
In Figs.~\ref{fig:qnm-schwarzschild-l1}
and~\ref{fig:qnm-schwarzschild-l2}, the non-Schwarzschild QNMs
approach the origin in the $r_h\omega$ plane, whereas
$2M\omega$ approaches finite, nonzero values.
Since $M\mu$ also approaches a nonzero constant, the relation
\begin{equation*}
 \frac{\omega}{\mu}=\frac{2M\omega}{2M\mu}
\end{equation*}
shows that both the real and imaginary parts of $\omega/\mu$
approach constants, as seen in Fig.~\ref{fig:qnm-ns-small-p}.
Thus, for all six families, including the massless-led mode,
the characteristic frequency scale at small $p$ is set by
$M^{-1}$ rather than $r_h^{-1}$.

Alternatively, at fixed $r_h$, the limit $p\to0$ corresponds to
increasing the Weyl-squared coupling $\alpha$.
In this case, $\mu\to0$, and Eq.~\eqref{eq:masses} gives
\begin{equation*}
 M=\sqrt{2\alpha}\,(M\mu),\qquad
 \omega=\frac{\omega/\mu}{\sqrt{2\alpha}}.
\end{equation*}
Since $M\mu$ and $\omega/\mu$ approach finite, nonzero values
on the non-Schwarzschild branch, the ADM mass increases as
$\sqrt{\alpha}$ at fixed horizon radius, while both the oscillation
frequencies and the damping rates decrease as $1/\sqrt{\alpha}$.
By contrast, the Schwarzschild geometry is independent of
$\alpha$, and its QNM frequencies approach the corresponding
massless-field values.
The Weyl-squared term affects not only the perturbation equations
but also the background geometry on the non-Schwarzschild branch,
accounting for the different behavior of the two spectra.

As $p \to p_{M=0}$ on the non-Schwarzschild
branch, the ADM mass tends to zero while the horizon
radius remains finite at fixed $\mu$, so that $2M\ll r_h$.
As shown in Figs.~\ref{fig:qnm-schwarzschild-l1}
and~\ref{fig:qnm-schwarzschild-l2}, $r_h\omega$ remains
finite and nonzero, whereas $2M\omega$ approaches the
origin in the complex plane due to the decreasing ADM
mass. The horizon radius rather than the ADM mass thus
provides a more appropriate scale for the QNM frequencies
in this regime.

\section{Quasibound states}
\label{sec:qbs}

Using the boundary conditions in
Sec.~\ref{sec:boundary-conditions}, we compute the QBS
frequencies of the special dipole and the two $\ell=2$
families with $S=-2$ and $S=0$, focusing on the
fundamental radial states ($n_r=0$) of the latter. Here $S$ labels the angular-momentum branches of the massive spin-2 QBSs. In the weak-binding, nonrelativistic limit, it is defined by $S \equiv L_{\mathrm{orb}}-\ell$, where $\ell$ is the total angular-momentum quantum number and $L_{\mathrm{orb}}$ is the orbital angular-momentum quantum number of the far-region wavefunction. Different values of $S$ distinguish different ways of combining orbital angular momentum with the intrinsic spin $s=2$, rather than different field spins. We retain these labels away from weak binding and on the non-Schwarzschild branch by continuously following the corresponding mode families.

\subsection{Schwarzschild black holes}
\label{sec:qbs-schwarzschild}

\begin{figure}[!tbp]
 \centering
 \includegraphics[width=\columnwidth]{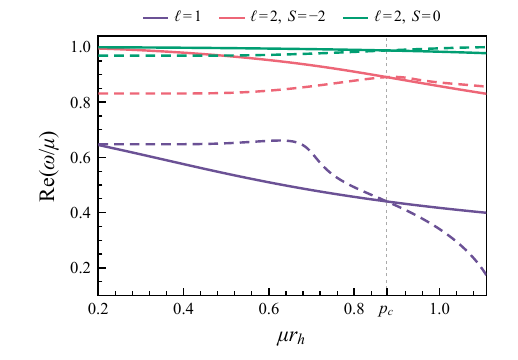}\\ \includegraphics[width=\columnwidth]{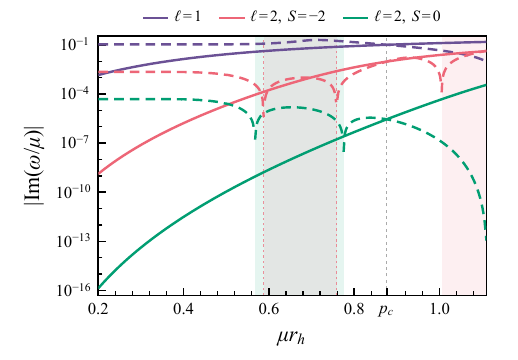}
 \caption{Polar QBSs on the Schwarzschild (solid) and
 non-Schwarzschild (dashed) backgrounds for
 $0.200\leq p\leq1.110$. The upper panel shows the real frequencies and lower panel shows  $|\omega_i|/\mu$ on a logarithmic scale.
 Both $\ell=2$ states have $n_r=0$.
 In lower panel, shading indicates growth ($\omega_i>0$) of the
 non-Schwarzschild $S=-2$ (pink) and $S=0$ (green) states;
 the overlapping region is bounded by thin dashed lines.}
 \label{fig:qbs-three}
\end{figure}

For $M\mu\ll1$, the far-region dynamics of ordinary QBSs
is described by the nonrelativistic effective
potential~\cite{Brito:2020lup},
\begin{equation*}
 U_{\rm eff}(r)\simeq
 -\frac{M\mu}{r}
 +\frac{L_{\rm orb}(L_{\rm orb}+1)}{2\mu r^2},
\end{equation*}
where $L_{\rm orb}=\ell+S$ is the orbital angular momentum.
The corresponding hydrogenic
spectrum is~\cite{Brito:2013wya,OuldElHadj:2024psw}
\begin{equation}
 \frac{\omega_r}{\mu}\simeq
 1-\frac{(M\mu)^2}{2N_{\rm H}^2}
 =1-\frac{p^2}{8N_{\rm H}^2},
 \label{eq:qbs-hydrogenic}
\end{equation}
where $N_{\rm H}=L_{\rm orb}+n_r+1$ is the principal
quantum number.
For the fundamental $\ell=2$ modes, the fractional binding
energy $\epsilon_b\equiv1-\omega_r/\mu$ is larger for
$S=-2$ ($N_{\rm H}=1$) than for $S=0$ ($N_{\rm H}=3$),
whose frequency lies close to the mass threshold
$\omega_r=\mu$, as shown in the upper panel of Fig.~\ref{fig:qbs-three}.

\begin{figure}[!tbp]
 \centering
 \includegraphics[width=\columnwidth]
 {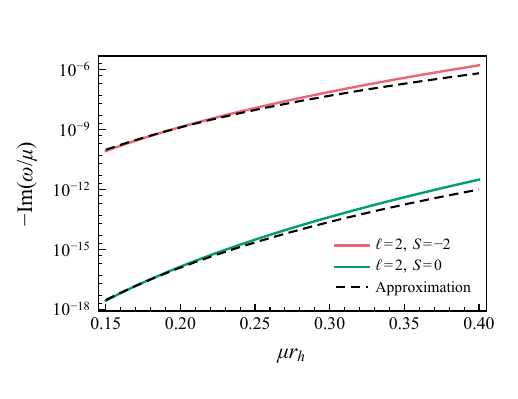}\\[-10pt]
 \includegraphics[width=\columnwidth]
 {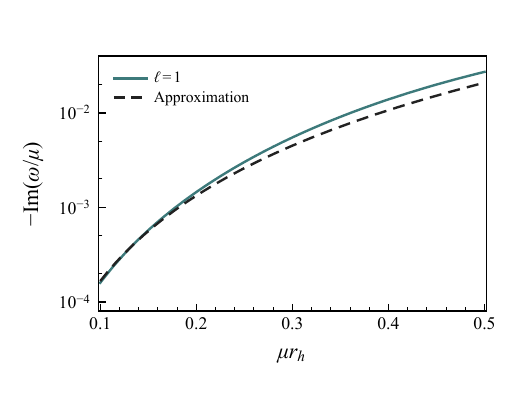}
 \caption{Small-mass decay rates of Schwarzschild polar QBSs
 for the fundamental $\ell=2$ states (the upper panel) and the special
 dipole (lower panel). The dashed curves in the upper panel are proportional to
 $(M\mu)^9$ and $(M\mu)^{13}$ for $S=-2$ and $S=0$,
 respectively, with the coefficient of the latter fixed
 by the small-$p$ numerical results.
 The dashed curve in the lower panel shows $\tfrac43(M\mu)^3$.}
 \label{fig:qbs-small-mass}
\end{figure}

The QBSs decay through horizon absorption, which is
suppressed for $S=0$ ($L_{\rm orb}=2$) by the centrifugal
term in $U_{\rm eff}$. This term is absent for
$S=-2$ ($L_{\rm orb}=0$).
In the small-mass limit, the decay rates of the hydrogenic
states obey~\cite{Brito:2013wya,OuldElHadj:2024psw}
\begin{equation}
 -\frac{\omega_i}{\mu}\propto(M\mu)^{4\ell+2S+5},
 \label{eq:qbs-width-scaling}
\end{equation}
which gives $(M\mu)^9$ and $(M\mu)^{13}$ for $S=-2$
and $S=0$, respectively, in agreement with the upper panel of
Fig.~\ref{fig:qbs-small-mass}.
At $p=0.200$, the decay rate of the $S=0$ state is
about seven orders of magnitude smaller than that of the
$S=-2$ state, as shown in the lower panel of Fig.~\ref{fig:qbs-three}.

The special dipole does not follow the hydrogenic spectrum,
retaining a nonzero fractional binding energy as
$M\mu\to0$~\cite{Brito:2013wya,OuldElHadj:2024psw}.
Its real frequency is well approximated by
$\omega_r/\mu\simeq0.72(1-M\mu)$ for
$0.100\leq p\leq0.500$~\cite{Brito:2013wya,OuldElHadj:2024psw}.
Its decay rate in the small-mass limit
is~\cite{OuldElHadj:2024psw}
\begin{equation}
 -\frac{\omega_i}{\mu}\simeq\frac43(M\mu)^3,
 \label{eq:qbs-dipole-width}
\end{equation}
in agreement with the lower panel of Fig.~\ref{fig:qbs-small-mass}.
The special dipole is thus much shorter lived than the
hydrogenic states at small $M\mu$.

\subsection{Non-Schwarzschild black holes}
\label{sec:qbs-nonschwarzschild}

The difference in ADM mass between the two black-hole branches
is reflected in the binding energies of their QBSs.
At fixed $p$ and $\mu$, the non-Schwarzschild black
hole has a larger ADM mass than its Schwarzschild counterpart
for $p<p_c$ and a smaller mass for $p>p_c$.
From Eq.~\eqref{eq:qbs-hydrogenic}, the fractional binding energy
of a hydrogenic state is proportional to $(M\mu)^2$ at fixed
$N_{\rm H}$, consistent with the stronger binding of the two
$\ell=2$ states for $p<p_c$ and their weaker binding for $p>p_c$
in the upper panel of Fig.~\ref{fig:qbs-three}.
As $p$ approaches $p_{M=0}$, the $S=0$ state approaches the mass
threshold, whereas the $S=-2$ state deviates from the hydrogenic
prediction and retains a substantial binding energy.

As for the QNMs discussed in Sec.~\ref{sec:qnm-nonschwarzschild},
the two black-hole branches exhibit different QBS spectra in
the small-$p$ limit. On Schwarzschild, $M\mu\to0$ as
$r_h\to0$ at fixed $\mu$, and the long-range Coulomb attraction
weakens. The fractional binding energies of the two hydrogenic
states vanish according to Eq.~\eqref{eq:qbs-hydrogenic},
whereas the special dipole retains a nonzero value.
The lifetimes of all three states diverge, as follows from
Eqs.~\eqref{eq:qbs-width-scaling} and~\eqref{eq:qbs-dipole-width}. On the non-Schwarzschild branch, however, the ADM mass
approaches $M\simeq0.623/\mu$ as $r_h\to0$, and the long-range
gravitational field remains nonvanishing.
Both the real and imaginary parts of $\omega/\mu$ approach
finite, nonzero values. The two hydrogenic families therefore
retain nonzero binding energies, and all three QBSs have
finite lifetimes even in the limit of a vanishing horizon radius,
as shown in Fig.~\ref{fig:qbs-three}.

\begin{figure*}[!t]
 \centering
 \includegraphics[width=\textwidth]{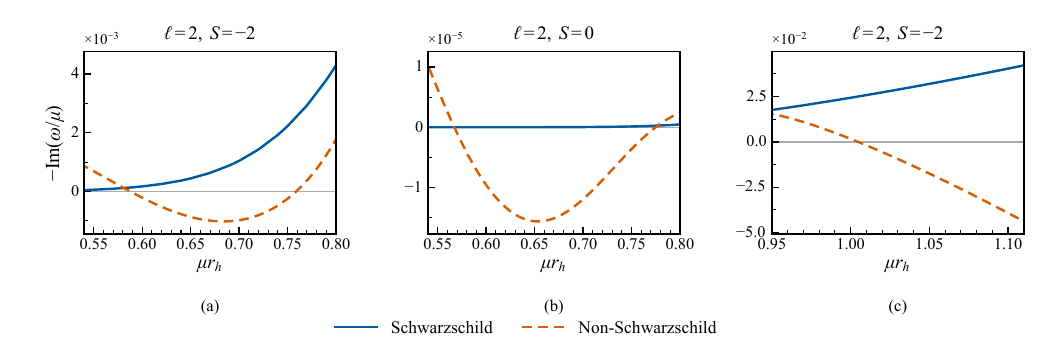}
 \caption{Signed imaginary parts $-\operatorname{Im}(\omega/\mu)$
 of the fundamental $\ell=2$ QBS frequencies on the
 Schwarzschild (solid) and non-Schwarzschild (dashed) branches
 near the growth intervals:
 (a) $S=-2$ and (b) $S=0$ for $p<p_c$, and (c) $S=-2$
 for $p>p_c$. Negative values indicate exponentially
 growing modes.}
 \label{fig:qbs-signed-width}
\end{figure*}

On the non-Schwarzschild branch, we find growing QBSs in both
$\ell=2$ families for $p<p_c$, as well as in the $S=-2$ family
for $p>p_c$, as shown in Fig.~\ref{fig:qbs-signed-width}.
The special dipole remains damped throughout the range studied.
For $\ell=2$, the coupling to the massless channel allows
energy to be radiated to infinity even though the massive
components decay exponentially, while no such radiative
channel exists for $\ell=1$.
Neglecting the contributions of the coupling terms to the
energy and fluxes, we write the mode energy as
$E_{\rm QBS}\simeq E_0+E_\mu$, where $E_0>0$ and $E_\mu<0$
due to the ghost nature of the massive spin-2
field~\cite{Hindawi:1995an,Salvio:2018crh}.
The energy fluxes into the horizon satisfy
$\mathcal F_H^{(0)}\geq0$ and $\mathcal F_H^{(\mu)}\leq0$,
while $\mathcal F_\infty>0$ arises from the outgoing
massless radiation.
From the energy balance
$2\omega_i E_{\rm QBS}=-\mathcal F_H-\mathcal F_\infty$,
we have
\begin{equation}
 \omega_i\propto
 \frac{\mathcal F_H^{(0)}+\mathcal F_\infty
       -|\mathcal F_H^{(\mu)}|}
 {|E_\mu|-E_0}.
 \label{eq:qbs-energy-balance}
\end{equation}
For $|E_\mu|>E_0$, growth occurs when
$\mathcal F_H^{(0)}+\mathcal F_\infty>|\mathcal F_H^{(\mu)}|$,
whereas for $|E_\mu|<E_0$, growth requires the opposite
inequality. In particular, the massless and massive channels decouple
at $p_c$, leaving only $E_\mu$ and $\mathcal F_H^{(\mu)}$
in Eq.~\eqref{eq:qbs-energy-balance}, so that $\omega_i<0$.

\section{Discussion and conclusions}
\label{sec:discussion}

We have derived a coupled second-order master system for polar
spin-2 perturbations of Schwarzschild and non-Schwarzschild black
holes in quadratic gravity, after separating the independent
spin-0 perturbation.
For $\ell\geq2$, the massless and massive channels decouple on
Schwarzschild but are coupled by the nonzero background Ricci
tensor on the non-Schwarzschild branch.
As in the axial sector~\cite{Antoniou:2024jku}, the coupling and
the modified background geometry shift the massless-led frequency
away from the Zerilli frequency.
We also find an avoided crossing between the Tensor and
massless-led modes near the bifurcation.

On the non-Schwarzschild branch, the characteristic time
scales of both QNMs and QBSs remain finite as $r_h\to0$
at fixed $\mu$, reflecting the separation between the horizon
and ADM mass scales.
At fixed $r_h$, these time scales increase as $\sqrt{\alpha}$
in the strong-coupling limit of the Weyl-squared term.
The departure of the $S=-2$ state from the hydrogenic
spectrum near the zero-mass point further shows that,
unlike on Schwarzschild, small $M\mu$ does not necessarily
imply weak binding for the hydrogenic families.

While all six QNM families considered remain damped, we find
growing quadrupolar QBSs on both sides of the bifurcation.
Of particular interest is the onset of instability of the
$S=-2$ state near $p\simeq1.005$, in the positive-mass region
where non-Schwarzschild black holes are stable against
monopole perturbations~\cite{Held:2022abx}.
This demonstrates the importance of higher multipoles and
the quasibound spectrum in assessing the linear stability
of black holes in quadratic gravity.
The competition between the positive- and negative-energy
contributions to the mode energy and boundary fluxes provides
a physical picture for the transitions between decay and growth.
Further calculations of these quantities would help clarify
the origin of the instabilities.

For ringdown observations, the excitation of these modes is
as important as their frequencies.
Calculations of radial infall on Schwarzschild show that the
radiative contribution of massive spin-2 modes is exponentially
suppressed at large $M\mu$~\cite{Antoniou:2026nhh}.
The coupling to the massless channel on the non-Schwarzschild
branch may alter this picture.
It would also be interesting to investigate whether the avoided
crossing is accompanied by resonant excitation~\cite{Takahashi:2025uwo}, and
whether the outgoing massless components of the QBSs leave
an imprint on the gravitational waveform.

Nonlinear time-domain simulations in quadratic
gravity~\cite{Held:2023aap} could reveal the subsequent
evolution of the unstable black holes.
Rotation is another natural extension of the present work,
building on the construction of slowly rotating black holes
in quadratic gravity~\cite{Sajadi:2023smm} and the linearized
equations on Kerr~\cite{Knoska:2025jdj}.
Extending our perturbation framework to rotating backgrounds
would allow us to investigate how rotation affects the
instabilities found here and whether massive QBSs undergo
superradiant growth, as found for massive scalar
fields~\cite{Dolan:2007mj} and spin-2
fields~\cite{Brito:2020lup,East:2023nsk,Dias:2023ynv}
around Kerr black holes.

\begin{acknowledgments}
Y.-S.~P. is supported by the National Key Research and Development Program of China under Grant No.~2021YFC2203004 and by the National Natural Science Foundation of China (NSFC) under Grant No.~12475064. J.~Z. is supported by the NSFC under Grant No.~E414660101. We used OpenAI
Codex for assistance with code. The authors reviewed and verified the results.

\end{acknowledgments}

\appendix

\section{Derivation of the polar master equations}
\label{app:reduction}

\subsection{Covariant linearization}
\label{app:covariant-linearization}

The metric perturbation determines the variations of the connection
and Ricci tensor,
\begin{align}
 \delta\Gamma^\lambda{}_{\mu\nu}
 &=\frac12\bar g^{\lambda\rho}
  (\bar\nabla_\mu h_{\nu\rho}+\bar\nabla_\nu h_{\mu\rho}
                         -\bar\nabla_\rho h_{\mu\nu}),\nonumber\\
 \delta R_{\mu\nu}[h]
 &=\bar\nabla_\lambda \delta\Gamma^\lambda{}_{\mu\nu}
                  -\bar\nabla_\nu \delta\Gamma^\lambda{}_{\mu\lambda}.
 \label{eq:connection-variation}
\end{align}
The Riemann tensor in Eq.~\eqref{eq:linear-tensor} varies as
\begin{equation}
 \begin{aligned}
 \delta R_{\mu\rho\nu\sigma}
 &=h_{\mu\lambda}\bar R^\lambda{}_{\rho\nu\sigma}\\
 &\quad+\bar g_{\mu\lambda}\bigl(
       \bar\nabla_\nu\delta\Gamma^\lambda{}_{\sigma\rho}
       -\bar\nabla_\sigma\delta\Gamma^\lambda{}_{\nu\rho}\bigr).
 \end{aligned}
 \label{eq:riemann-variation}
\end{equation}
Including the variation of the inverse metric in the auxiliary-field
contractions gives
\begin{align}
 \delta(f^{\rho\sigma})
 ={}&\bar g^{\rho\alpha}\bar g^{\sigma\beta}\delta f_{\alpha\beta}
       -h^{\rho\lambda}\bar f_\lambda{}^\sigma
       -h^{\sigma\lambda}\bar f_\lambda{}^\rho,\nonumber\\
 \delta(f_{\rho\sigma}f^{\rho\sigma})
 ={}&2\bar f^{\rho\sigma}\delta f_{\rho\sigma}
       -2h^{\rho\sigma}\bar f_{\rho\lambda}\bar f_\sigma{}^\lambda.
 \label{eq:auxiliary-contractions}
\end{align}
The variation of the wave operator acting on $\bar f_{\mu\nu}$ is
\begin{align}
 (\delta\Box)\bar f_{\mu\nu}={}&
 -h^{\rho\sigma}\bar\nabla_\rho\bar\nabla_\sigma \bar f_{\mu\nu}
 -\bar g^{\rho\sigma}\delta\Gamma^\lambda{}_{\rho\sigma}
                       \bar\nabla_\lambda \bar f_{\mu\nu}\nonumber\\
 &-2\bar g^{\rho\sigma}\delta\Gamma^\lambda{}_{\rho\mu}
                       \bar\nabla_\sigma \bar f_{\lambda\nu}
 -2\bar g^{\rho\sigma}\delta\Gamma^\lambda{}_{\rho\nu}
                       \bar\nabla_\sigma \bar f_{\mu\lambda}\nonumber\\
 &-\bar g^{\rho\sigma}
      (\bar\nabla_\rho\delta\Gamma^\lambda{}_{\sigma\mu})\bar f_{\lambda\nu}
 -\bar g^{\rho\sigma}
      (\bar\nabla_\rho\delta\Gamma^\lambda{}_{\sigma\nu})\bar f_{\mu\lambda}.
 \label{eq:wave-operator-variation}
\end{align}

\onecolumngrid
\subsection{Radial component equations}
\label{app:radial-components}

The following radial relations use the conventions of
Sec.~\ref{sec:harmonics-constraints}, before imposing the dipole
condition~\eqref{eq:dipole-gauge}. For $\ell=1$, the following relations apply with
$\Lambda=2$ and $\lambda=0$, except for the $(AB)_T$
relation of the metric equation, which is absent.

The components of the metric equation~\eqref{eq:linear-metric} are
\begin{align}
 (tt):\quad Q_0={}&-\frac B2H_0''
 -B\left(\frac u2+\frac v4+\frac1r\right)H_0'
 -\frac{Bu}{4}H_2'+\frac{Bu}{2}K'
 +\frac{\sigma B}{A}
       \left[H_1'+\left(\frac v2+\frac2r\right)H_1\right]
 \nonumber\\
 &+\left(\rho_t+\frac{\Lambda}{2r^2}\right)H_0
 +\left(\rho_t-\frac{\sigma^2}{2A}\right)H_2
 -\frac{\sigma^2}{A}K,
 \label{eq:metric-tt-component}\displaybreak[1]\\
 (tr):\quad Q_1={}&-\sigma K'+\frac{\sigma}{r}H_2
 +\sigma\left(\frac u2-\frac1r\right)K
 +\left(\rho_t+\frac{\Lambda}{2r^2}\right)H_1,
 \label{eq:metric-tr-component}\displaybreak[1]\\
 (rr):\quad Q_2={}&\frac B2H_0''-BK''
 +B\left(\frac u2+\frac v4\right)H_0'
 +B\left(\frac u4+\frac1r\right)H_2'
 -B\left(\frac v2+\frac2r\right)K'
 \nonumber\\
 &-\frac{\sigma B}{A}
       \left(H_1'+\frac v2H_1\right)
 +\left(\frac{\Lambda}{2r^2}+\frac{\sigma^2}{2A}\right)H_2,
 \label{eq:metric-rr-component}\displaybreak[1]\\
 (tA):\quad 2\eta_0={}&
 BH_1'+\frac{B(u+v)}2H_1-\sigma(H_2+K),
 \label{eq:metric-ta-component}\displaybreak[1]\\
 (rA):\quad 2\eta_1={}&
 H_0'-K'+\left(\frac u2-\frac1r\right)H_0
 +\left(\frac u2+\frac1r\right)H_2-\frac{\sigma}{A}H_1,
 \label{eq:metric-ra-component}\displaybreak[1]\\
 (AB)_L:\quad Q_L={}&-\frac B2K''
 -B\left(\frac{u+v}{4}+\frac2r\right)K'
 +\frac{B}{2r}(H_0'+H_2')-\frac{\sigma B}{rA}H_1
 \nonumber\\
 &-\frac{\Lambda}{4r^2}(H_0-H_2)
 +\left(\frac1{r^2}-\rho_o\right)(H_2-K)
 +\left(\frac{\Lambda}{2r^2}+\frac{\sigma^2}{2A}\right)K,
 \label{eq:metric-angular-trace}\displaybreak[1]\\
 (AB)_T:\quad G={}&\frac{H_0-H_2}{2r^2}.
 \label{eq:metric-angular-tf}
\end{align}

The $tr$, $rr$, and $rA$ components of the auxiliary-field
equation~\eqref{eq:linear-tensor} are
\begin{align}
 (tr):\quad 0=\mathcal A_{tr}={}&
 B(Q_1''-\rho_tH_1'')
 +B\left(\frac{-u+3v}{2}+\frac2r\right)(Q_1'-\rho_tH_1')
 -2B\rho_t'H_1'
 +\frac{\sigma}{2}(\rho_t-\rho_r)(H_0'+H_2')-2\sigma\rho_oK'
 \nonumber\\
 &+\left[-\mu^2-\frac{\sigma^2}{A}+\frac{B''}{2}
 -\frac{Bu(3u+v)}4-\frac{2Bu}{r}
 +\frac{1-3B-\Lambda}{r^2}\right](Q_1-\rho_tH_1)
 \nonumber\\
 &+\sigma u\left[(Q_0-\rho_tH_0)+(Q_2-\rho_rH_2)-\rho_tK\right]
 +\frac{2\Lambda}{r^3}\eta_0
 +\sigma\left(\rho_t'-\rho_r'-\frac{2\rho_r}{r}\right)H_2
 +\frac{2\sigma\rho_o}{r}K
 \nonumber\\
 &+\bigg[B\rho_t'(u-v)+2\rho_t\rho_r
 -\frac{\rho_t^2+\rho_r^2+2\rho_o^2}{2}
 -\left(\mu^2+\frac{\Lambda}{r^2}\right)\rho_t
 \nonumber\\
 &\qquad+(\rho_r-\rho_t)\left(\frac{Bu^2}{2}+\frac{\sigma^2}{A}\right)
 +\frac{2Bu}{r}(\rho_r-\rho_o)\bigg]H_1,
 \label{eq:auxiliary-tr-component}\displaybreak[1]\\[4pt]
 (rr):\quad 0=\mathcal A_{rr}={}&
 B\left[(Q_2-\rho_rH_2)''+\rho_tH_0''-2\rho_oK''\right]
 +B\left(\frac{u+v}{2}+\frac2r\right)(Q_2-\rho_rH_2)'
 \nonumber\\
 &+B\left(-\frac{\rho_r'}2+\rho_ru+\frac{\rho_tv}2\right)
 (H_0'-2\sigma H_1/A)-\frac{2B\rho_t\sigma}{A}H_1'
 +B\left(-\frac{\rho_r'}2+\frac{2\rho_o}{r}+\frac{\rho_tu}2\right)H_2'
 \nonumber\\
 &+B\left(\rho_r'-\frac{4\rho_r}{r}-\rho_ov\right)K'
 -\left(\mu^2+\frac{\sigma^2}{A}+\rho_r+\frac{Bu^2}{2}
 +\frac{\Lambda+4B}{r^2}\right)(Q_2-\rho_rH_2)
 \nonumber\\
 &+\frac{2B\sigma u}{A}Q_1+\frac{4\Lambda B}{r^3}\eta_1
 -\left[Bu\left(\frac u2+\frac2r\right)+\rho_t\right](Q_0-\rho_tH_0)
 +2\left(\frac{3B-1}{r^2}+\rho_r+\rho_o\right)(Q_L-\rho_oK)
 \nonumber\\
 &+\left[\frac{\Lambda\rho_o}{r^2}
 -\frac{\rho_t^2+\rho_r^2+2\rho_o^2}{2}
 -\mu^2\rho_r+\frac{\sigma^2\rho_t}{A}\right]H_2,
 \label{eq:auxiliary-rr-component}\displaybreak[1]\\[4pt]
 (rA):\quad 0=\mathcal A_{rA}={}&
 B\eta_1''+\frac{B(u+3v)}2\eta_1'
 +\rho_tH_0'+\frac{\rho_o-\rho_r}{2}H_2'
 +\frac{\rho_r-3\rho_o}{2}K'
 \nonumber\\
 &+\left[-\mu^2-\frac{\sigma^2}{A}+\frac{B''}{2}
 +\frac B4(v-u)\left(u+\frac2r\right)
 +\frac{1-5B-\Lambda}{r^2}\right]\eta_1
 +\frac{\sigma u}{A}\eta_0+\frac2r(Q_2-Q_L+\lambda G)
 \nonumber\\
 &+\frac{\rho_r+\rho_o}{4}
 \left[u(H_0-3H_2)+\frac{6\sigma}{A}H_1\right]
 +(\rho_o'-\rho_r')H_2
 +\frac{(3\rho_o-\rho_t)H_0+(3\rho_o-5\rho_r)H_2+4\rho_oK}{2r}.
 \label{eq:auxiliary-ra-component}
\end{align}

The trace constraint~\eqref{eq:trace-constraint} gives
\begin{equation}
 Q_0=Q_2+2Q_L+\rho_tH_0-\rho_rH_2-2\rho_oK,
 \label{eq:trace-amplitude}
\end{equation}
and the $t$, $r$, and $A$ components of the divergence
constraint~\eqref{eq:bianchi-constraint} are
\begin{align}
 (t):\quad 0={}&B\left[(Q_1-\rho_tH_1)'
 +\left(\frac{u+v}{2}+\frac2r\right)(Q_1-\rho_tH_1)\right]
 -\frac{\Lambda}{r^2}\eta_0\nonumber\\
 &+\sigma\left[-Q_0+\rho_tH_0+\frac{\rho_t-\rho_r}{2}H_2
 +(\rho_t-\rho_o)K\right],
 \label{eq:radial-bianchi-time}\displaybreak[1]\\
 (r):\quad 0={}&(Q_2-\rho_rH_2)'
 +\frac{\rho_t-\rho_r}{2}H_0'
 +(\rho_r-\rho_o)K'
 +\left(\frac u2+\frac2r\right)(Q_2-\rho_rH_2)\nonumber\\
 &+\frac u2(Q_0-\rho_tH_0)
 -\frac2r(Q_L-\rho_oK)-\frac{\sigma}{A}(Q_1-\rho_rH_1)
 -\frac{\Lambda}{r^2}\eta_1,
 \label{eq:radial-bianchi-radial}\displaybreak[1]\\
 (A):\quad 0={}&B\left[\eta_1'
       +\left(\frac{u+v}{2}+\frac2r\right)\eta_1\right]
 -\frac{\sigma}{A}\eta_0+Q_L-\rho_oK-\lambda G\nonumber\\
 &+\frac{\rho_t-\rho_o}{2}H_0
 +\frac{\rho_o-\rho_r}{2}H_2.
 \label{eq:radial-bianchi-angular}
\end{align}
\twocolumngrid

\subsection{Schwarzschild master fields at \texorpdfstring{$p=0$}{p=0}}
\label{app:zero-mass-projections}

We construct the master fields $\Phi_a$ that decouple
the radial system associated with
Eq.~\eqref{eq:zero-mass-tt}, using the auxiliary-field
amplitudes defined in Eq.~\eqref{eq:auxiliary-harmonics}.
The trace constraint gives $Q_0=Q_2+2Q_L$.
For $\sigma\ne0$, the angular component of the divergence
constraint in Eq.~\eqref{eq:zero-mass-tt} gives
\begin{equation}
 \eta_0=\frac{F}{\sigma}
 \left[F\eta_1'+\left(F'+\frac{2F}{r}\right)\eta_1
       +Q_L-\lambda G\right].
 \label{eq:zero-mass-angular-constraint}
\end{equation}
Following Ref.~\cite{Berndtson:2007gsc}, we introduce
the combination $C=(Q_1-\eta_0')/\sigma$ for the
construction of the scalar and vector master fields.
For $\ell\ge2$, the amplitudes $Q_1$ and $Q_2$ are
reconstructed using Eq.~\eqref{eq:auxiliary-reconstruction},
whereas for $\ell=1$ we use
Eq.~\eqref{eq:auxiliary-reconstruction} together with
Eq.~\eqref{eq:dipole-embedding}.
Differentiating Eq.~\eqref{eq:zero-mass-angular-constraint}
and eliminating $\eta_1''$ using the $rA$ component of
Eq.~\eqref{eq:zero-mass-tt}, we express $\eta_0'$ in terms
of the radial amplitudes and their first derivatives.

\emph{Higher multipoles ($\ell\ge2$).}
The scalar and vector master fields take the form
\begin{align}
 \Phi_S={}&\lambda(\lambda+1)rG-(\lambda+1)(\eta_1+C)
 \nonumber\\
 &-2\sigma r^2Q_1-(2\lambda+3)rQ_2\nonumber\\
 &+\frac{(6\lambda+9)M-(3\lambda+5)r+2\sigma^2r^3}{F}Q_L
 \nonumber\\
 &+\frac{2(\lambda+1)(2\sigma^2r^3-M)}
             {\sigma Fr^2}\eta_0,
 \label{eq:zero-mass-scalar}\\
 \Phi_V={}&r(Q_L+\lambda G)-F\eta_1
           +2FC+\frac{2F'}{\sigma}\eta_0.
 \label{eq:zero-mass-vector}
\end{align}
For the tensor channel, we apply the Zerilli--Moncrief
construction~\cite{Moncrief:1974am,Martel:2005ir} to the auxiliary-field
perturbation. Introducing $P_r=\eta_1-r^2G'/2$, we define
\begin{equation}
 \begin{aligned}
 K_T&=Q_L+(\lambda+1)G-\frac{2F}{r}P_r,\\
 H_{2T}&=Q_2-2FP_r'-F'P_r.
 \end{aligned}
 \label{eq:zero-mass-tensor-amplitudes}
\end{equation}
The tensor master field is then
\begin{equation}
 \Phi_T=\frac{r}{\lambda+1}
 \left[K_T+\frac{F}{\lambda+3M/r}
                  (H_{2T}-rK_T')\right].
 \label{eq:zero-mass-tensor}
\end{equation}
The terms proportional to $P_r'$ cancel in $H_{2T}-rK_T'$,
so that $\Phi_T$ also depends only on the radial amplitudes
and their first derivatives.

\emph{Dipole ($\ell=1$).}
The tensor harmonic $Y_{AB}$ vanishes, and the tensor
master field is absent. Setting $\lambda=0$ and $G=0$
in Eqs.~\eqref{eq:zero-mass-scalar}
and~\eqref{eq:zero-mass-vector} gives
\begin{align}
 \Phi_S={}&-(\eta_1+C)-2\sigma r^2Q_1-3rQ_2\nonumber\\
 &+\frac{9M-5r+2\sigma^2r^3}{F}Q_L
 +\frac{2(2\sigma^2r^3-M)}{\sigma Fr^2}\eta_0,
 \label{eq:zero-mass-dipole-scalar}\\
 \Phi_V={}&rQ_L-F\eta_1+2FC+\frac{2F'}{\sigma}\eta_0.
 \label{eq:zero-mass-dipole-vector}
\end{align}

Taking second derivatives of the master fields with
respect to $r_*$ and eliminating higher radial derivatives
using the $tr$, $rr$, and $rA$ components of the tensor
equation and the constraints in Eq.~\eqref{eq:zero-mass-tt},
we obtain the decoupled wave equations
\eqref{eq:zero-mass-waves}, with the potentials
given in Eqs.~\eqref{eq:zerilli-potential}
and~\eqref{eq:zero-mass-potentials}.

\section{Numerical methods}
\label{app:implementation}

\subsection{Background equations and horizon series}
\label{app:background-expansion}

For the metric~\eqref{eq:background}, the trace condition $\bar R=0$
gives
\begin{equation}
 \begin{aligned}
 A''={}&\frac{A'^2}{2A}-\frac{A'B'}{2B}-\frac{2A'}r\\
       &-\frac{2AB'}{rB}-\frac{2A(B-1)}{r^2B}.
 \end{aligned}
 \label{eq:background-a-equation}
\end{equation}
Using this relation and its derivatives in the background $rr$
component of Eq.~\eqref{eq:auxiliary-tensor-eom}, with
$\bar f_{\mu\nu}=-\bar R_{\mu\nu}/\mu^2$, gives the independent equation
\begin{equation}
 B''=\frac{\mathcal N_B}{2r^2A^2B(rA'-2A)},
 \label{eq:background-b-equation}
\end{equation}
where
\begin{align}
 \mathcal N_B={}&4rA^3B'-rABB'(r^2A'^2+2rAA'+4A^2)\nonumber\\
 &+4A^2B\bigl[\mu^2r^3A'+A(\mu^2r^2+2)\bigr]\nonumber\\
 &+B^2\bigl(r^3A'^3-3r^2AA'^2-8A^3\bigr)\nonumber\\
 &-3r^2A^3B'^2-4\mu^2r^2A^3.
 \label{eq:background-b-numerator}
\end{align}
We integrate the background equations outward from the horizon.
With $x=r-r_h$, the initial series is
\begin{equation}
 A=a_1x(1+\widehat a_2x+\cdots),\qquad
 B=b_1x+b_2x^2+\cdots,
 \label{eq:background-series}
\end{equation}
where $b_1$ parameterizes the solutions and $a_1$ is fixed by
$A(\infty)=1$. The first subleading coefficients are~\cite{Lu:2015cqa}
\begin{align}
 \widehat a_2&=\frac{1-2b_1r_h}{b_1r_h^2}
                   +\frac{\mu^2(1-b_1r_h)}{4b_1^2r_h},\nonumber\\
 b_2&=\frac{1-2b_1r_h}{r_h^2}
                   -\frac{3\mu^2(1-b_1r_h)}{4b_1r_h}.
 \label{eq:background-series-coefficients}
\end{align}
Higher coefficients follow recursively from the same equations.

\subsection{Near-horizon and asymptotic expansions}
\label{app:boundary-expansions}

Near the horizon, we use the weighted variables
$\boldsymbol\Phi_H$ of Eq.~\eqref{eq:horizon-variables}.
Regularity in ingoing Eddington--Finkelstein coordinates
relates the $rA$ and $tA$ components of $\delta f_{\mu\nu}$
through
$e^{\ii\omega r_*}(\sqrt{AB}\,\eta_1-\eta_0)=O(x)$.
The leading radial equation is
\begin{equation}
 \begin{aligned}
 \boldsymbol\Phi_H''
 &+\left[\frac{\mathsf I}{x}+O(1)\right]
       \boldsymbol\Phi_H'\\
 &+\left[\frac{\omega^2\mathsf I}{4\kappa_H^2x^2}
       +O(x^{-1})\right]\boldsymbol\Phi_H=0.
 \end{aligned}
 \label{eq:horizon-operator}
\end{equation}
Its Frobenius indices are $\vartheta=\pm\ii\omega/(2\kappa_H)$.
Choosing the ingoing root and factoring out
$e^{-\ii\omega r_*}$ leaves a regular series with $N$
independent leading amplitudes.

At large radius, the inverse-power expansion of the radial
system in the asymptotic variables $\boldsymbol\Phi_\infty$
of Eq.~\eqref{eq:infinity-variables} takes the form
\begin{equation}
 \boldsymbol\Phi_\infty''
 +O(r^{-2})\boldsymbol\Phi_\infty'
 +\mathsf Q_\infty\boldsymbol\Phi_\infty=0,
 \label{eq:infinity-operator}
\end{equation}
with
\begin{equation}
 \begin{aligned}
 \mathsf Q_\infty={}&\omega^2\mathsf I-\mathsf M_\infty^2\\
 &+\frac{2M}{r}
 \left(2\omega^2\mathsf I-\mathsf M_\infty^2\right)
 +O(r^{-2}).
 \end{aligned}
 \label{eq:infinity-operator-series}
\end{equation}
Here $\mathsf M_\infty^2=\mu^2\operatorname{diag}(0,1,1,1)$
for $\ell\ge2$ and $\mathsf M_\infty^2=\mu^2\mathsf I$
for $\ell=1$. The two leading orders determine the
exponential and Coulomb factors of
Eq.~\eqref{eq:infinity-phases}.
We expand each allowed channel in inverse powers of $r$,
with coefficients determined order by order.
On the non-Schwarzschild branch, the Yukawa tails of the
background introduce exponentially suppressed corrections
beyond the inverse-power series, without modifying the
leading asymptotic factors.

\subsection{Continued-fraction method}
\label{app:continued-fractions}

On Schwarzschild, we factor out the asymptotic behavior of
the massive amplitudes at the horizon and at infinity and
expand the remaining functions as
$\sum_{j=0}^{\infty}\boldsymbol u_j z^j$, where $z=1-r_h/r$.
Substitution into the master equations yields a matrix-valued
recurrence relation, which we reduce to three terms by block
Gaussian elimination~\cite{Pani:2013pma,Antoniou:2026nhh},
\begin{equation}
 \begin{aligned}
 \mathsf A_0\boldsymbol u_1+\mathsf B_0\boldsymbol u_0&=0,\\
 \mathsf A_j\boldsymbol u_{j+1}+\mathsf B_j\boldsymbol u_j
 +\mathsf C_j\boldsymbol u_{j-1}&=0,\qquad j\ge1,
 \end{aligned}
 \label{eq:cf-three-term}
\end{equation}
where $\mathsf A_j$, $\mathsf B_j$, and $\mathsf C_j$ are
the reduced recurrence coefficients. Introducing the
transfer matrices through
$\boldsymbol u_{j+1}=\mathsf R_j\boldsymbol u_j$,
we obtain the backward recursion
\begin{equation}
 \mathsf R_{j-1}
 =-(\mathsf B_j+\mathsf A_j\mathsf R_j)^{-1}\mathsf C_j.
 \label{eq:cf-backward}
\end{equation}
The $j=0$ recurrence gives the spectral condition
\begin{equation}
 \det(\mathsf B_0+\mathsf A_0\mathsf R_0)=0.
 \label{eq:cf-condition}
\end{equation}
The massless quadrupole is treated analogously using the
scalar Zerilli equation.

\begin{figure*}[!t]
 \centering
 \includegraphics[width=\textwidth]{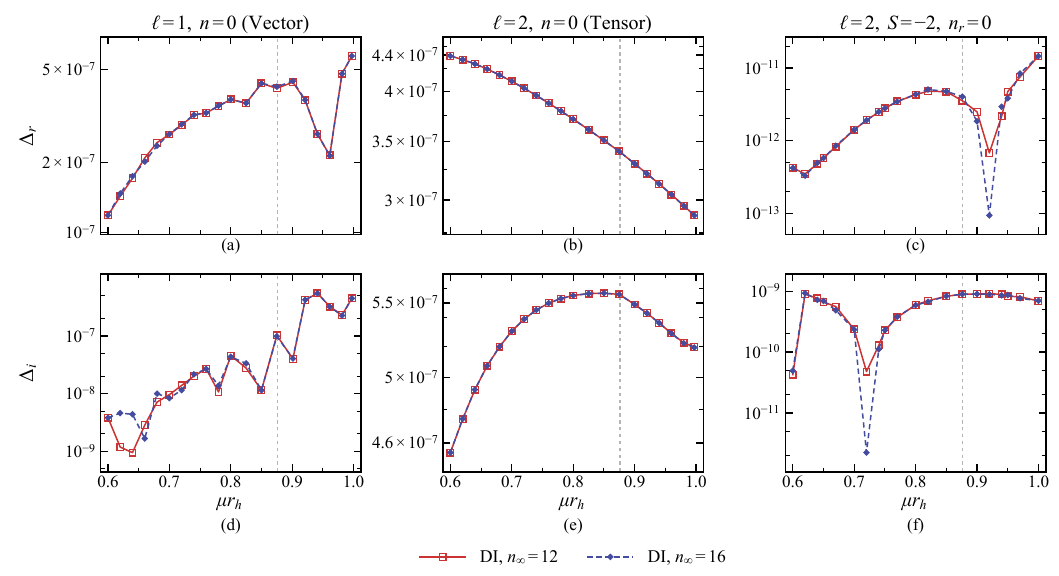}
 \caption{Relative differences between the CF and DI
 frequencies on the Schwarzschild background, defined as
 $\Delta_j=|\omega_j^{\rm DI}-\omega_j^{\rm CF}|/
 |\omega_j^{\rm CF}|$ ($j=r,i$).
 From left to right, the columns show the fundamental
 $\ell=1$ Vector and $\ell=2$ Tensor QNMs and the
 $\ell=2$, $S=-2$, $n_r=0$ QBS.
 Panels (a)--(c) show $\Delta_r$ and panels (d)--(f) show
 $\Delta_i$.
 The CF truncation depths are $D=800$, $200$, and $400$,
 respectively, and the DI calculations use $n_H=6$ with
 $n_\infty=12$ and $16$.
 The vertical dashed lines mark the bifurcation point $p_c$.}
 \label{fig:validation-cf-di}
\end{figure*}

To initialize the backward recursion, we derive the
large-order expansion of the transfer matrix from the
original recurrence following Ref.~\cite{Nollert:1993zz},
\begin{equation}
 \mathsf R_j\sim\mathsf I+\frac{s\mathsf I}{\sqrt j}
                  +\frac{\mathsf T_2}{j}+\cdots,
 \label{eq:cf-tail}
\end{equation}
where $s^2=-2\ii kr_h$ for the massive systems and
$s^2=-2\ii\omega r_h$ for the Zerilli equation.
We choose the root with $\operatorname{Re}s<0$, retain
terms through $j^{-2}$, and use a right $[2/2]$ Pad\'e
approximant in $j^{-1/2}$ to initialize $\mathsf R_D$
at the truncation depth $D$.
For QBSs, the same procedure is applied on the decaying
branch $k=\ii\varkappa$.

\subsection{Direct integration and matching}
\label{app:integration-matching}

We solve the coupled master equations by direct integration~\cite{Pani:2013pma,Antoniou:2024jku}
and matching. For a trial frequency $\omega$, the boundary
expansions of Appendix~\ref{app:boundary-expansions} provide
$N$ independent ingoing solutions at the horizon and $N$
independent solutions satisfying the outer boundary conditions.
We integrate the horizon solutions outward along the real
axis and the outer solutions inward along the contours
described below to a common matching radius $r_m$.
Let $\mathsf U_H$ and $\mathsf U_\infty$ be the matrices
whose columns are the corresponding solutions for $\Ps_\ell$.
Matching the master variables and their radial derivatives
at $r_m$ gives the spectral condition
\begin{equation}
 \left.
 \det
 \begin{pmatrix}
  \mathsf U_H & -\mathsf U_\infty\\
  \mathsf U_H' & -\mathsf U_\infty'
 \end{pmatrix}
 \right|_{r=r_m}=0.
 \label{eq:di-matching}
\end{equation}

For damped QNMs, the outgoing solutions grow exponentially
along the real radial axis. We therefore use a complex radial contour~\cite{Glampedakis:2003dn},
choosing $r=r_m+\ii y$ so that the outgoing exponential
factors decay as $y$ increases. The outer solutions are
integrated from large $y$ down to $y=0$, with the background
continued along the same contour. During integration, the
solution bases are periodically reorthonormalized to maintain
numerical conditioning.

For QBSs, we choose a ray in the complex $r$ plane
along which both the decaying massive component and,
when present, the outgoing massless component decrease
exponentially:
\begin{equation}
 \begin{gathered}
 r=r_0+\rho e^{\ii\theta},\qquad \rho\ge0,\\
 \operatorname{Re}(\varkappa e^{\ii\theta})>0,\qquad
 \operatorname{Re}(\ii\omega e^{\ii\theta})<0,
 \end{gathered}
 \label{eq:qbs-contour}
\end{equation}
where $r_0$ lies on the real axis and the second inequality
applies only when a massless channel is present.
The outer solutions are integrated inward along the ray
to $r_0$ and then along the real axis to $r_m$.

\section{Numerical accuracy}
\label{app:validation}

Doubling the continued-fraction (CF) truncation depth $D$ at
representative points on Schwarzschild yields relative changes
in each frequency component below $5\times10^{-6}$ for QNMs
and $5\times10^{-8}$ for QBSs. For direct integration (DI) on
the non-Schwarzschild branch, increasing the horizon and infinity
expansion orders separately from $n_H=6$ to 8 and from
$n_\infty=12$ to 16 gives relative changes below $3\times10^{-8}$
for four representative modes. These results indicate that the
frequencies are well converged with respect to the adopted
truncations.

Figure~\ref{fig:validation-cf-di} shows the relative differences
between the CF and DI frequencies on Schwarzschild at 20 values
of $p$ per family in the interval $0.6\leq p\leq1$, retaining
the full four-channel system in the DI calculations for
$\ell=2$.
For both choices of $n_\infty$, the relative differences
$\Delta_r$ and $\Delta_i$ remain below $6\times10^{-7}$
for the QNMs and $10^{-9}$ for the QBS.
Increasing $n_\infty$ from 12 to 16 does not substantially
change the overall level of agreement.
The four-channel system also reproduces the Zerilli frequency
at $p=0.9$ with absolute differences below $1.6\times10^{-8}$
in both components of $r_h\omega$.

\begin{table}[!tbp]
 \centering
 \caption{Imaginary parts of the fundamental $S=-2$ quadrupole
 QBS frequencies on the non-Schwarzschild branch near the
 onset of instability. The standard and refined calculations
 use boundary expansion orders $(n_H,n_\infty)=(6,12)$ and
 $(8,16)$, respectively. The last column gives the absolute
 difference $d_I=|\omega_i^{\rm ref}-\omega_i^{\rm std}|/\mu$.}
 \label{tab:validation-instability}
 \begin{ruledtabular}
 \begin{tabular}{rccc}
 $p$ &
 $10^3\omega_i^{\rm std}/\mu$ &
 $10^3\omega_i^{\rm ref}/\mu$ &
 $10^{12}d_I$ \\
 \hline
 1.00000 & $-1.6224904312$ & $-1.6224904272$ & 3.951 \\
 1.00125 & $-1.1892200385$ & $-1.1892200344$ & 4.054 \\
 1.00250 & $-0.7531213363$ & $-0.7531213304$ & 5.890 \\
 1.00375 & $-0.3142549552$ & $-0.3142549526$ & 2.537 \\
 1.00500 & $+0.1273212066$ & $+0.1273212115$ & 4.837 \\
 1.00625 & $+0.5715518730$ & $+0.5715518763$ & 3.272 \\
 1.00750 & $+1.0183842111$ & $+1.0183842174$ & 6.326 \\
 \end{tabular}
 \end{ruledtabular}
\end{table}
\FloatBarrier

To verify the quadrupolar instability in the region where
non-Schwarzschild black holes are stable against monopole
perturbations, we recompute the fundamental $S=-2$ QBS
near its onset with higher-order boundary expansions,
a longer outer integration contour, and increased integration
precision.
As shown in Table~\ref{tab:validation-instability}, the resulting
changes in $\omega_i/\mu$ do not exceed $6.33\times10^{-12}$,
well below the magnitude of the imaginary part at each sampled
point. The sign of $\omega_i$ remains unchanged at all seven
points, placing the transition from decay to growth between
$p=1.00375$ and $1.00500$.

\clearpage

\renewcommand{\bibpreamble}{\interlinepenalty=10000\relax}
\bibliographystyle{apsrev4-2}
\bibliography{references}

\end{document}